\documentclass[twocolumn]{aastex701}

\usepackage{booktabs}
\usepackage{xcolor}
\usepackage{multirow}
\usepackage{footmisc}

\usepackage{subcaption}
\shorttitle{The DESI Transients Survey. II}
\shortauthors{Yu, Hall, et al.}

\begin{document}

\newcommand{\mcwilliams}{
    McWilliams Center for Cosmology and Astrophysics,
    Department of Physics,
    Carnegie Mellon University,
    5000 Forbes Avenue, Pittsburgh, PA 15213
}

\title{The DESI Transients Survey. II: Convolutional Neural Networks and Transformers for the Automated Classification of Transients (CoNNTACT)}

\author[0009-0000-3814-100X]{Emma E. Yu}
\affiliation{\mcwilliams}
\email[show]{emmaeyu1@gmail.com}

\author[0000-0002-9364-5419]{Xander J. Hall}
\affiliation{\mcwilliams}
\email[show]{xhall@cmu.edu}

\author[0000-0002-6011-0530]{Antonella Palmese}
\affiliation{\mcwilliams}
\email{palmese@cmu.edu}

\author[0000-0003-3433-2698]{Ariel Amsellem}
\affiliation{\mcwilliams}
\email{aamselle@andrew.cmu.edu}

\author[0000-0001-5537-4710]{Segev BenZvi}
\affiliation{Department of Physics \& Astronomy, University of Rochester, 206 Bausch and Lomb Hall, P.O. Box 270171, Rochester, NY 14627-0171, USA}
\email{sbenzvi@ur.rochester.edu}

\author{Jessica Nicole Aguilar}
\affiliation{Lawrence Berkeley National Laboratory, 1 Cyclotron Road, Berkeley, CA 94720, USA}
\email{jaguilar@lbl.gov}

\author[0000-0001-6098-7247]{Steven Ahlen}
\affiliation{Department of Physics, Boston University, 590 Commonwealth Avenue, Boston, MA 02215 USA}
\email{ahlen@bu.edu}

\author[0000-0001-5998-3986]{Alejandro Aviles}
\affiliation{Instituto Avanzado de Cosmolog\'{i}a A.~C., San Marcos 11 - Atenas 202. Magdalena Contreras. Ciudad de M\'{e}xico C.~P.~10720, M\'{e}xico}
\affiliation{Instituto de Ciencias F\'{i}sicas, Universidad Nacional Aut\'onoma de M\'exico, Av. Universidad s/n, Cuernavaca, Morelos, C.~P.~62210, M\'exico}
\email{aviles@icf.unam.mx}

\author[0000-0003-0467-5438]{Florian Beutler}
\affiliation{Institute for Astronomy, University of Edinburgh, Royal Observatory, Blackford Hill, Edinburgh EH9 3HJ, UK}
\email{florian.beutler@ed.ac.uk}

\author[0000-0001-9712-0006]{Davide Bianchi}
\affiliation{Dipartimento di Fisica ``Aldo Pontremoli'', Universit\`a degli Studi di Milano, Via Celoria 16, I-20133 Milano, Italy}
\affiliation{INAF-Osservatorio Astronomico di Brera, Via Brera 28, 20122 Milano, Italy}
\email{davide.bianchi1@unimi.it}

\author{David Brooks}
\affiliation{Department of Physics \& Astronomy, University College London, Gower Street, London, WC1E 6BT, UK}
\email{david.brooks@ucl.ac.uk}

\author[0000-0003-3044-5150]{Aurelio Carnero Rosell}
\affiliation{Departamento de Astrof\'{i}sica, Universidad de La Laguna (ULL), E-38206, La Laguna, Tenerife, Spain}
\affiliation{Instituto de Astrof\'{i}sica de Canarias, C/ V\'{i}a L\'{a}ctea, s/n, E-38205 La Laguna, Tenerife, Spain}
\email{acarnero@iac.es}

\author{Todd Claybaugh}
\affiliation{Lawrence Berkeley National Laboratory, 1 Cyclotron Road, Berkeley, CA 94720, USA}
\email{tmclaybaugh@lbl.gov}

\author[0000-0002-2169-0595]{Andrei Cuceu}
\affiliation{Lawrence Berkeley National Laboratory, 1 Cyclotron Road, Berkeley, CA 94720, USA}
\email{acuceu@lbl.gov}

\author[0000-0002-1769-1640]{Axel de la Macorra}
\affiliation{Instituto de F\'{i}sica, Universidad Nacional Aut\'{o}noma de M\'{e}xico,  Circuito de la Investigaci\'{o}n Cient\'{i}fica, Ciudad Universitaria, Cd. de M\'{e}xico  C.~P.~04510,  M\'{e}xico}
\email{macorra@fisica.unam.mx}

\author[0000-0002-3033-7312]{Andreu Font-Ribera}  
\affiliation{Instituci\'{o} Catalana de Recerca i Estudis Avan\c{c}ats, Passeig de Llu\'{\i}s Companys, 23, 08010 Barcelona, Spain}
\affiliation{Institut de F\'{i}sica d'Altes Energies (IFAE), The Barcelona Institute of Science and Technology, Edifici Cn, Campus UAB, 08193 Bellaterra (Barcelona), Spain}
\email{afont@ifae.es}

\author[0000-0002-2890-3725]{Jaime E. Forero-Romero}
\affiliation{Departamento de F\'isica, Universidad de los Andes, Cra. 1 No. 18A-10, Edificio Ip, CP 111711, Bogot\'a, Colombia}
\affiliation{Observatorio Astron\'omico, Universidad de los Andes, Cra. 1 No. 18A-10, Edificio H, CP 111711 Bogot\'a, Colombia}
\email{je.forero@uniandes.edu.co}

\author[0000-0001-9632-0815]{Enrique Gazta\~naga}
\affiliation{Institut d'Estudis Espacials de Catalunya (IEEC), c/ Esteve Terradas 1, Edifici RDIT, Campus PMT-UPC, 08860 Castelldefels, Spain}
\affiliation{Institute of Cosmology and Gravitation, University of Portsmouth, Dennis Sciama Building, Portsmouth, PO1 3FX, UK}
\affiliation{Institute of Space Sciences, ICE-CSIC, Campus UAB, Carrer de Can Magrans s/n, 08913 Bellaterra, Barcelona, Spain}
\email{gaztanaga@gmail.com}

\author[0000-0003-3142-233X]{Satya Gontcho A Gontcho}
\affiliation{University of Virginia, Department of Astronomy, Charlottesville, VA 22904, USA}
\email{satya@virginia.edu}

\author[0000-0003-4089-6924]{Alma Xochitl Gonzalez-Morales}  
\affiliation{Departamento de F\'{\i}sica, DCI-Campus Le\'{o}n, Universidad de Guanajuato, Loma del Bosque 103, Le\'{o}n, Guanajuato C.~P.~37150, M\'{e}xico}
\email{gonzalez.alma@ugto.mx}

\author{Gaston Gutierrez}  
\affiliation{Fermi National Accelerator Laboratory, PO Box 500, Batavia, IL 60510, USA}
\email{gaston@fnal.gov}

\author[0000-0002-9136-9609]{Hiram K. Herrera-Alcantar}  
\affiliation{Institut d'Astrophysique de Paris. 98 bis boulevard Arago. 75014 Paris, France}
\affiliation{Center for Cosmology and AstroParticle Physics, The Ohio State University, 191 West Woodruff Avenue, Columbus, OH 43210, USA}
\affiliation{Department of Astronomy, The Ohio State University, 4055 McPherson Laboratory, 140 W 18th Avenue, Columbus, OH 43210, USA}
\affiliation{IRFU, CEA, Universit\'{e} Paris-Saclay, F-91191 Gif-sur-Yvette, France}
\affiliation{The Ohio State University, Columbus, 43210 OH, USA}
\email{herrera.301@osu.edu}

\author[0000-0002-6024-466X]{Mustapha Ishak}
\affiliation{Department of Physics, The University of Texas at Dallas, 800 W. Campbell Rd., Richardson, TX 75080, USA}
\email{mishak@utdallas.edu}

\author[0000-0001-8528-3473]{Jorge Jimenez}
\affiliation{Institut de F\'{i}sica d'Altes Energies (IFAE), The Barcelona Institute of Science and Technology, Edifici Cn, Campus UAB, 08193 Bellaterra (Barcelona), Spain}
\email{jjimenez@ifae.es}

\author{Robert Kehoe}
\affiliation{Department of Physics, Southern Methodist University, 3215 Daniel Avenue, Dallas, TX 75275, USA}
\email{kehoe@physics.smu.edu}

\author[0000-0002-8828-5463]{David Kirkby}
\affiliation{Department of Physics and Astronomy, University of California, Irvine, 92697, USA}
\email{dkirkby@uci.edu}

\author[0000-0001-6356-7424]{Anthony Kremin}
\affiliation{Lawrence Berkeley National Laboratory, 1 Cyclotron Road, Berkeley, CA 94720, USA}
\email{akremin@lbl.gov}

\author[0000-0003-1838-8528]{Martin Landriau}
\affiliation{Lawrence Berkeley National Laboratory, 1 Cyclotron Road, Berkeley, CA 94720, USA}
\email{mlandriau@lbl.gov}

\author[0000-0001-7178-8868]{Laurent Le Guillou}
\affiliation{Sorbonne Universit\'{e}, CNRS/IN2P3, Laboratoire de Physique Nucl\'{e}aire et de Hautes Energies (LPNHE), FR-75005 Paris, France}
\email{llg@lpnhe.in2p3.fr}

\author[0000-0003-1887-1018]{Michael E. Levi}  
\affiliation{Lawrence Berkeley National Laboratory, 1 Cyclotron Road, Berkeley, CA 94720, USA}
\email{melevi@lbl.gov}

\author[0000-0002-1125-7384]{Aaron Meisner}
\affiliation{NSF NOIRLab, 950 N. Cherry Ave., Tucson, AZ 85719, USA}
\email{aaron.meisner@noirlab.edu}

\author[0000-0002-6610-4836]{Ramon Miquel}
\affiliation{Instituci\'{o} Catalana de Recerca i Estudis Avan\c{c}ats, Passeig de Llu\'{i}s Companys, 23, 08010 Barcelona, Spain}
\affiliation{Institut de F\'{i}sica d'Altes Energies (IFAE), The Barcelona Institute of Science and Technology, Edifici Cn, Campus UAB, 08193 Bellaterra (Barcelona), Spain}
\email{rmiquel@ifae.es}

\author[0000-0001-9070-3102]{Seshadri Nadathur}
\affiliation{Institute of Cosmology and Gravitation, University of Portsmouth, Dennis Sciama Building, Portsmouth, PO1 3FX, UK}
\email{seshadri.nadathur@port.ac.uk}

\author[0000-0002-4637-2868]{Enrique Paillas}
\affiliation{Instituto de Estudios Astrof\'isicos, Facultad de Ingenier\'ia y Ciencias, Universidad Diego Portales, Av. Ej\'ercito Libertador 441, Santiago, Chile}
\email{enrique.paillas@udp.cl}

\author[0000-0003-3188-784X]{Nathalie Palanque-Delabrouille}  
\affiliation{IRFU, CEA, Universit\'{e} Paris-Saclay, F-91191 Gif-sur-Yvette, France}
\affiliation{Lawrence Berkeley National Laboratory, 1 Cyclotron Road, Berkeley, CA 94720, USA}
\email{npalanque-delabrouille@lbl.gov}

\author[0000-0002-0644-5727]{Will Percival}
\affiliation{Department of Physics and Astronomy, University of Waterloo, 200 University Ave W, Waterloo, ON N2L 3G1, Canada}
\affiliation{Perimeter Institute for Theoretical Physics, 31 Caroline St. North, Waterloo, ON N2L 2Y5, Canada}
\affiliation{Waterloo Centre for Astrophysics, University of Waterloo, 200 University Ave W, Waterloo, ON N2L 3G1, Canada}
\email{will.percival@uwaterloo.ca}

\author[0000-0001-7145-8674]{Francisco Prada}
\affiliation{Instituto de Astrof\'{i}sica de Andaluc\'{i}a (CSIC), Glorieta de la Astronom\'{i}a, s/n, E-18008 Granada, Spain}
\email{fprada@iaa.es}

\author[0000-0001-6979-0125]{Ignasi P\'erez-R\`afols}
\affiliation{Departament de F\'isica, EEBE, Universitat Polit\`ecnica de Catalunya, c/Eduard Maristany 10, 08930 Barcelona, Spain}
\email{ignasi.perez.rafols@upc.edu}

\author[0000-0002-3500-6635]{Corentin Ravoux}
\affiliation{Universit\'{e} Clermont-Auvergne, CNRS, LPCA, 63000 Clermont-Ferrand, France}
\email{corentin.ravoux@clermont.in2p3.fr}

\author{Graziano Rossi}
\affiliation{Department of Physics and Astronomy, Sejong University, 209 Neungdong-ro, Gwangjin-gu, Seoul 05006, Republic of Korea}
\email{graziano@sejong.ac.kr}

\author[0000-0002-1609-5687]{Lado Samushia}  
\affiliation{Abastumani Astrophysical Observatory, Tbilisi, GE-0179, Georgia}
\affiliation{Department of Physics, Kansas State University, 116 Cardwell Hall, Manhattan, KS 66506, USA}
\email{lado@phys.ksu.edu}

\author[0000-0002-9646-8198]{Eusebio Sanchez}
\affiliation{CIEMAT, Avenida Complutense 40, E-28040 Madrid, Spain}
\email{eusebio.sanchez@ciemat.es}

\author[0000-0002-0408-5633]{Christoph Saulder}
\affiliation{Max Planck Institute for Extraterrestrial Physics, Gie\ss enbachstra\ss e 1, 85748 Garching, Germany}
\email{csaulder@mpe.mpg.de}

\author{David Schlegel}
\affiliation{Lawrence Berkeley National Laboratory, 1 Cyclotron Road, Berkeley, CA 94720, USA}
\email{djschlegel@lbl.gov}

\author{Michael Schubnell}  
\affiliation{Department of Physics, University of Michigan, 450 Church Street, Ann Arbor, MI 48109, USA}
\affiliation{University of Michigan, 500 S. State Street, Ann Arbor, MI 48109, USA}
\email{schubnel@umich.edu}

\author[0000-0002-3461-0320]{Joseph Harry Silber}
\affiliation{Lawrence Berkeley National Laboratory, 1 Cyclotron Road, Berkeley, CA 94720, USA}
\email{jhsilber@lbl.gov}

\author[0000-0002-2949-2155]{Małgorzata Siudek}
\affiliation{Institute of Space Sciences, ICE-CSIC, Campus UAB, Carrer de Can Magrans s/n, 08913 Bellaterra, Barcelona, Spain}
\affiliation{Instituto de Astrof\'{i}sica de Canarias, C/ V\'{i}a L\'{a}ctea, s/n, E-38205 La Laguna, Tenerife, Spain}
\email{msiudek@iac.es}

\author[0000-0003-1704-0781]{Gregory Tarl\'{e}}
\affiliation{University of Michigan, 500 S. State Street, Ann Arbor, MI 48109, USA}
\email{gtarle@umich.edu}

\author{Benjamin Alan Weaver}
\affiliation{NSF NOIRLab, 950 N. Cherry Ave., Tucson, AZ 85719, USA}
\email{benjamin.weaver@noirlab.edu}

\collaboration{all}{The Dark Energy Spectroscopic Instrument Collaboration}

\begin{abstract}
Automated methods of classifying transients have become increasingly useful as spectroscopic surveys grow to tens of millions of observations. We present a convolutional neural network (CNN) designed to classify transient spectra collected by the Dark Energy Spectroscopic Instrument (DESI). We also explore a tokenized transformer architecture as an alternative, redshift-invariant approach that learns the relative positions of spectral features without depending on their absolute position. Both models are trained to classify 8 categories of spectra: Type Ia, Type II, and Type Ib/Ic supernovae (SNe), kilonovae, tidal disruption events (TDEs), stars, quasars, and galaxies. To form our training set, we injected transient spectra onto real DESI galaxy spectra and then processed them through DESI's pipelines to produce realistic simulated observations. After training, we validated both models against a sample of 1563 spectroscopically confirmed DESI transients, galaxies, quasars, and stars. Evaluated on this sample, the transformer achieved an average recall of 80\% weighted across all classes and a weighted average F1-score of 79\%, compared to 76\% for both metrics for the CNN. {When evaluated on a held-out set of simulated training data, the transformer achieved a weighted recall and F1-score of 97\%, compared to 96\% for the CNN.} Deploying the transformer across {DESI's first five years of data} yielded $\sim580$ confirmed transients, of which 318 were newly classified, comprising 167 SN Ia, 94 SN II, 56 SN Ib/c, and 1 TDE. We aim to deploy these methods as part of the DESI pipeline to identify new transient candidates nightly.
\end{abstract}


\section{Introduction} 
\label{sec:introduction}

Astronomical transients provide a wealth of information about the workings of our universe and insights into fundamental astrophysical processes. For core-collapse supernovae, early and nebular-phase spectra constrain progenitor mass-loss histories \citep{jerkstrand_progenitor_2012} while anchoring multi-messenger connections to neutrinos and gamma-ray bursts \citep{galama_unusual_1998}. Thermonuclear supernovae serve as essential standard candles for measuring cosmic expansion and constraining the Hubble tension \citep{riess_observational_1998, valentino_cosmoverse_2025}. Meanwhile, tidal disruption events (TDEs) offer critical constraints on supermassive black hole properties and nuclear stellar dynamics \citep{gezari_tidal_2013, velzen_seventeen_2021}. The DESI Transients Survey \citep[DTS;][]{hall_desi_2026} was established to identify such transients by cross-matching spectra from the second data release of the Dark Energy Spectroscopic Instrument \citep[DESI;][]{collaboration_desi_2016,collaboration_desi_2025} with the Transient Name Server (TNS) and obtaining dedicated observations through DESI's spare-fiber program. This effort spectroscopically classified 250 transients, most of which lacked prior classifications. This work builds on that effort by introducing automated methods to classify transient spectra accurately and efficiently as soon as they are observed with DESI. {This is especially timely given that DTS continues to take new DESI observations of LSST alerts. Furthermore, the LIGO/Virgo/KAGRA gravitational wave (GW) detectors are set to begin their Intermediate Run 1 (IR1) in 2027, and the DESI Gravitational Wave Cosmology program \citep{2023RNAAS...7..250B,amsellem_probing_2025} will also be taking observations of GW localization regions. Complementary methods of transient detection using a variational autoencoder are also being deployed (Qiu et al., in prep.). As these new DESI observing programs get underway, automated frameworks will satisfy the critical need for rapid, efficient detection and classification of newly observed transients.}

Although spectroscopy has long provided the ``gold standard'' for the classification of transients, transient discovery is much more abundant in photometric data sets since photometry occupies a larger volume of the data collected. Given the efficiency of imaging and the expansive data volume generated by photometric surveys, machine-learning models have become a standard tool for photometric transient classification. Examples include deep learning frameworks to classify transients directly from light curves \citep{muthukrishna_rapid_2019}, Gaussian Process augmentation to enrich photometric training sets \citep{boone_avocado_2019}, and the incorporation of contextual metadata and multi-band imagery alongside light curves to inform classifications \citep{shah_leveraging_2026}. However, light curve classifiers miss out on the more distinguishable spectral features of transients. To overcome this limitation, several major campaigns including the Zwicky Transient Facility Bright Transient Survey \citep[BTS;][]{fremling_zwicky_2020, perley_zwicky_2020, rehemtulla_zwicky_2024}, the Census of the Local Universe \citep[CLU;][]{cook_census_2019, de_zwicky_2020}, the Public ESO Spectroscopic Survey of Transient Objects \citep[PESSTO;][]{smartt_pessto_2015}, and the Complete Astronomical Transient Survey within 150 Mpc \citep[CATS-150;][]{das_ztf_2025}, have taken on the observational effort required to build extensive spectroscopically classified samples.

Machine-aided spectral classification methods also have a long history. For example, \citet{madgwick_sdss_2003} used PCA-based decomposition to detect Type Ia supernovae in spectra from the Sloan Digital Sky Survey DR1 \citep[SDSS;][]{abazajian_first_2003}. Other approaches, such as SuperNova IDentification \citep[SNID;][]{blondin_determining_2007}, employed cross-correlation techniques to compare observed spectra against a library of templates for rapid classification, redshift estimation, and phase determination. Around the same time, \citet{howell_gemini_2005} introduced template-fitting techniques using $\chi^2$ minimization to isolate supernova signatures from host-galaxy contamination, demonstrating that accounting for host flux significantly improves spectroscopic confirmation rates. This methodology was later modernized into Python as Next Generation SuperFit \citep[NGSF;][]{goldwasser_next_2022}, which optimizes over supernova templates, host galaxy spectra, and extinction coefficients. Blends of spectral decomposition and template matching have also been used successfully in spectroscopic discovery; see, e.g., \cite{graur_discovery_2013}.

More recently, spectroscopic transient classifiers have explored a variety of deep-learning methods. For instance, DASH \citep{muthukrishna_dash_2019} uses a convolutional neural network (CNN) that has learned supernova features within a matching algorithm. In a comparative evaluation of NGSF, SNID, and DASH, \citet{kim_how_2024} found that NGSF achieved the highest overall classification accuracy. While this suggests that traditional template-matching algorithms remain exceptionally competitive in overall accuracy, deep-learning models can excel when optimized for specific tasks. For example, SNIascore \citep{fremling_sniascore_2021}, a recurrent neural network trained on BTS spectra, achieves high precision on a single class by isolating Type Ia supernovae with a 90\% recall rate and a false positive rate below 0.6\%. Additionally, Supernova Tagging and Classification \citep[STag;][]{davison_stag_2022, davison_stagii_2025} trained neural networks and a logistic regressor on simulated DESI spectra to classify supernovae, achieving 99\% accuracy on simulated DESI SN Ia spectra and recovering 2 of 8 real spectra that passed quality cuts.

Multimodal classifiers have also been developed for spectral classification and inference. For instance, AstroCLIP \citep{parker_astroclip_2024} embeds the images and spectra of galaxies into a physically meaningful latent space to extract galaxy properties, photometric redshifts, and other attributes. Maven \citep{zhang_maven_2024} is a foundation model trained to provide both supernova classifications and redshift estimations by analyzing both spectral and photometric inputs. Similarly, AppleCiDEr \citep{junell_applying_2026, xu_applecider_2026} employs both transformers and convolutional neural networks to classify transients based on their photometry, image, cutouts, metadata, and spectra. While most classification methods discussed thus far focus on differentiating supernova subtypes, \citet{10.1093/mnras/staf262} developed a decision tree ensemble to identify TDEs from PESSTO spectra, achieving an overall accuracy of 88.23\%.

Recently, transformers have been used to both identify and classify transient spectra. \citet{serrano_bell_performance_2026} uses pretrained vision transformers to successfully classify various SN spectra from a variety of different instruments. Meanwhile, \citet{zheng_two_2026} utilized a PCA-Transformer classifier to spectroscopically identify two archival TDEs within SDSS DR7 \citep{abazajian_seventh_2009}. However, both methods were applied to rest-frame spectra, requiring some \textit{a priori} method of redshift determination. In this work, we develop a redshift-invariant classifier which does not require a redshift measurement.

Our exploration into Convolutional Neural Networks and Transformers for the Automated Classification of Transients (CoNNTACT) aims to find a fast and precise transient classifier for spectra from DESI's third data release (DESI DR3), which comprises over 72 million spectra. We plan to deploy this classifier on DESI's \texttt{daily} reduction to classify transient spectra as they are observed. To do this, we explore a CNN and a tokenized transformer. The CNN network architecture extends the DESI Transient Identification Pipeline \citep[\texttt{DESITrIP};][]{desitrip_2026} to include rarer events such as kilonovae (KNe) and TDEs and optimizes model performance for the targets observed in DESI DR3. Meanwhile, the transformer model draws inspiration from established vision transformer architectures \citep{dosovitskiy_image_2020} while incorporating spectral tokenization \citep{shen_universal_2025} to assist in extracting meaningful spectral features. Since our primary objective is to build an effective transient classifier optimized for DESI spectroscopy, we draw all training and validation data from {DESI DR2 \citep{collaboration_desi_2025}} and its ongoing spare fiber program \citep{hall_desi_2026}.

This paper is structured as follows. {Section \ref{sec:data} describes the creation of our training dataset as well as the methods used to obtain the validation set of real DESI spectra.} Section \ref{sec:methods} discusses the architecture and training procedures for the CNN and transformer, respectively. Section~\ref{sec:results} presents the validation results for both classifiers, and Section~\ref{sec:classifications} reports the results of running our pipeline on the \texttt{matterhorn} data release DESI spectra, an internal version of DR3. Finally, Section~\ref{sec:conclusion} summarizes our conclusions and discusses potential applications to upcoming spectroscopic surveys.

\section{Data}
\label{sec:data}
\subsection{DESI}

Mounted on the Mayall 4-meter telescope at Kitt Peak National Observatory, DESI is a fiber-fed, robotic spectrograph (\citealt{desi_collaboration_overview_2022}\footnote{\label{fn:desi_note}DESI Collaboration Key Paper}). Capable of recording spectra from nearly 5000 targets simultaneously across an ${\sim}8$\,deg$^2$ field \citep{miller_optical_2024, poppett_overview_2024}, DESI is carrying out an eight-year, $\sim$17,000 deg$^2$ sky survey. When complete, the survey is expected to yield 63 million spectroscopically confirmed galaxies and quasars, exceeding the original projection of 39 million \citep{desi_collaboration_desi_2016-1}. An instrument of this scale requires a suite of dedicated software pipelines and data products to support its operations \citep{guy_spectroscopic_2023, schlafly_survey_2023}.

The main goal of DESI is to study dark energy. Cosmological constraints were derived from clustering analyses (\citealt{desi_collaboration_desi_2024}\footref{fn:desi_note}; \citealt{collaboration_desi_2025}\footref{fn:desi_note}) using the First Data Release (DR1; \citealt{collaboration_data_2026}\footref{fn:desi_note}) and DR2. Yet, in this work, we demonstrate DESI's potential for transient discovery and classification.

\subsection{Training Data}
\label{sec:tdata}

To form our training dataset, we injected simulated supernova, kilonova, and TDE spectra into real DESI galaxy spectra, scaling each transient to a physically motivated peak absolute magnitude at its host's luminosity distance to be consistent with the luminosities of other transients within the galaxy. We drew host galaxy spectra from both the bright and dark survey DESI programs \citep{schlafly_survey_2023}, weighting our selection toward the redshifts and bluer spectra of supernova-forming galaxies. We used the \texttt{redrock} \citep{Redrock.Bailey.2024} spectroscopic pipeline to identify such galaxies. 

Since transient features are rare among \texttt{redrock}-classified galaxies \citep{hall_desi_2026}, we take the \texttt{redrock} galaxy classification as truth. We supplemented those galaxies with the host spectra of TNS-reported transients observed by DESI outside the transients' window of activity. Supernova and kilonova spectra were modeled using \verb|SNCosmo| \citep{Barbary_SNCosmo}, drawing on Type-Ia templates from \citet{hsiao_k-corrections_2007} and core-collapse supernova templates from \citet{vincenzi_spectrophotometric_2019}. Kilonova spectra were generated from model grids based on the work of \citet{kasen_origin_2017}, implemented as a custom \verb|SNCosmo| source. Similarly, the TDE template was drawn from TDE simulations by \citet{magill_mallorn_2025} initially made for LSST.

For each simulated event, we used the host galaxy's redshift and best-fit spectral template from the \texttt{redrock} \citep{Redrock.Bailey.2024} to compute the underlying host flux. The transient spectrum was rescaled to the desired magnitude offset in the DECam $r$ band using the \texttt{speclite} photometry package \citep{speclite_code}, passed through DESI's \texttt{quickspectra} pipeline (\texttt{desisim}) to add realistic instrumental and sky noise appropriate to each tile's observing conditions, and coadded with the corresponding real host-galaxy spectrum using \texttt{desispec} to produce the final simulated observation. The training spectra used for the galaxy, quasar, and star categories are all real DESI DR2 spectra. They were selected based on \texttt{redrock} classifications. {Unless stated otherwise, all DESI spectra referred to in this paper are \texttt{cumulative} spectra, meaning they have been coadded across exposures and nights. While our classification pipeline is designed to be run on nightly spectra, \texttt{matterhorn} only contains cumulative spectra.}

\subsection{Validation Data}
\label{sec:vdata}

To validate each model, we used a set of real DESI spectra obtained from the DESI Transients Survey \citep{hall_desi_2026}. This dataset combines spectra obtained from two sources: first, DESI's spare fiber program, in which transients identified by various wide-field surveys provided Targets of Opportunity for spectroscopic follow-up; and second, DESI's serendipitous observations of transients, which we identified by cross-matching reports from the Transient Name Server \citep[TNS;][]{iau_tns} to observed DESI spectra. Appendix~\ref{sec:appendix_fiber} contains the exact breakdown of how each transient spectrum was sourced. If the DESI observation occurred within 30 days before or 120 days after the event was reported on TNS, we saved it and ran the spectrum through NGSF to identify potential transients. This time range is consistent with \citet{hall_desi_2026} and was chosen to ensure we capture supernovae at redshift $\lesssim 0.5$ \citep{filippenko_optical_1997} as well as TDEs, which are slower. For all candidates, classifications from NGSF were visually inspected to ensure accuracy, and also to pick out any potential TDEs or KNe. After visual inspection, we were left with a set of 1563 classified spectra from DESI's \texttt{daily} reduction. The distributions of spectra across classes for both the training and validation data are specified in Table \ref{tab:class_counts}.

\begin{deluxetable}{lrr}
\tablecaption{Number of spectra per class in the training and validation sets. \label{tab:class_counts}}
\tablehead{
\colhead{Class} & \colhead{Training} & \colhead{{Validation (Real Spectra)}}
}
\startdata
GALAXY & 2,503,721 & 478 \\
QSO    & 520,824   & 200 \\
STAR   & 472,845   & 53  \\
Ia     & 127,984   & 627 \\
II     & 235,126   & 131 \\
Ib/c   & 354,673   & 66  \\
KN     & 102,992   & 0   \\
TDE    & 176,916   & 8   \\
\hline
Total  & 4,495,081 & 1,563 \\
\enddata
\tablecomments{Training counts are the simulated spectra in the CNN's training pool, pooled across the five cross-validation folds. Quasars at $z > 2.93$ are excluded because their spectra lie entirely blueward of the CNN's rest-frame window. Each fold model is trained on about 72\% of the spectra, with about 8\% used for early stopping and 20\% held out. The validation set contains no kilonovae.}
\end{deluxetable}

Appendix~\ref{sec:appendix_spectra} contains per-class plots of the training and validation spectra (Figures~\ref{fig:training_spectra_by_class} and~\ref{fig:validation_spectra_per_class}) and their redshift distributions (Table~\ref{tab:redshift_ranges}).

\section{Methods}
\label{sec:methods}

\subsection{Convolutional Neural Network Model} 
\label{sec:cnn}

\subsubsection{Architecture}
\label{sec:architecture}
The CNN classifier, based on the model in \verb|DESITrIP|, comprises four convolutional layers described in Table~\ref{tab:snnet_architecture}.

\begin{figure*}[ht]
\centering
\includegraphics[width=\textwidth]{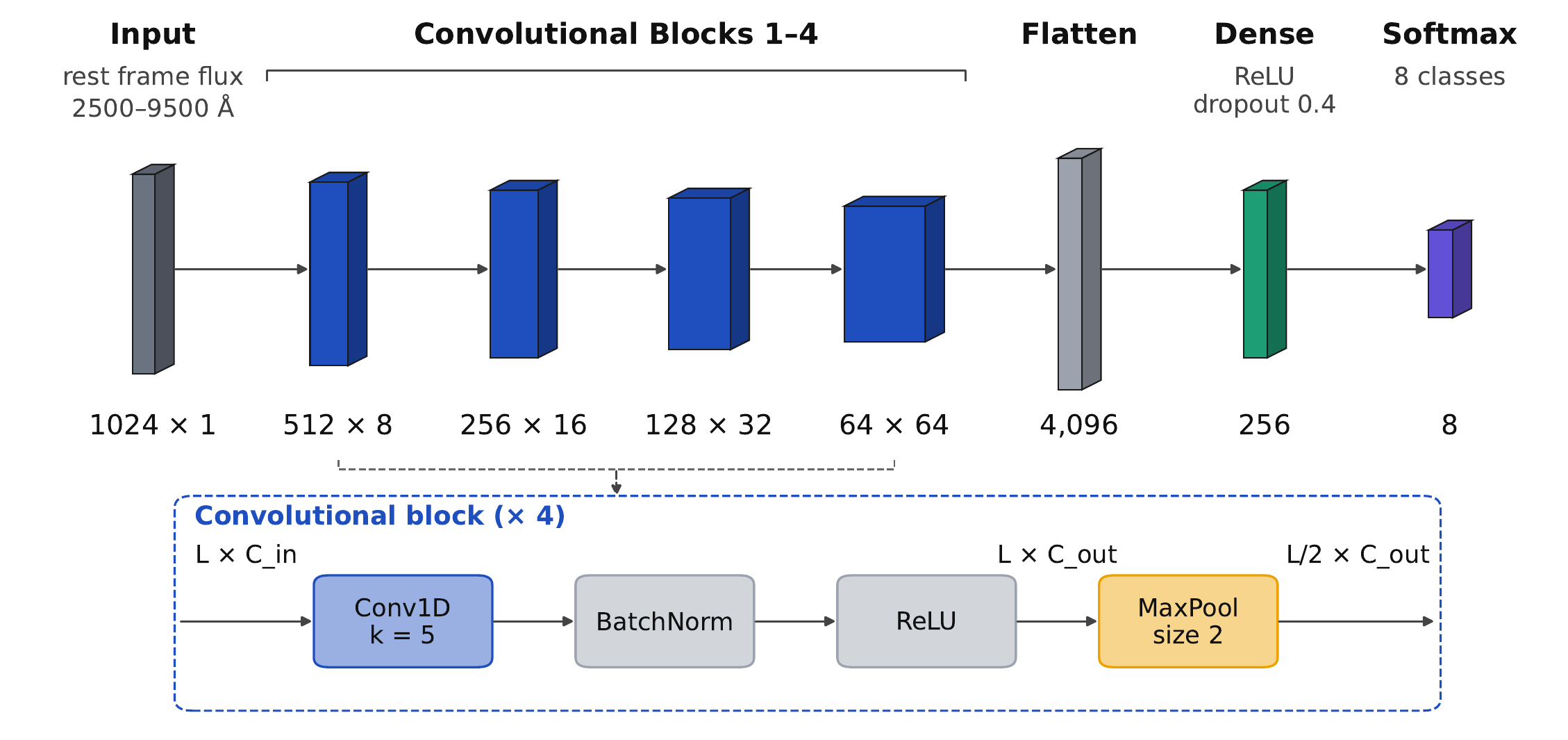}
\caption{Diagram of the CNN's architecture featuring a zoomed-in view of the repeated convolutional block structure. In each convolutional block the filter width is doubled while the spatial resolution is halved by the MaxPool layer. The height of each slab represents the vector length while the width represents the number of channels. The slanted faces are for visualization purposes only.}
\label{fig:snnet_architecture}
\end{figure*}

This architecture applies a hierarchical feature extraction pattern, using repeated blocks of convolution, batch normalization, activation, and maxpooling with increasing filter width and decreasing spatial resolution with a dense classifier head. This structure allows the model to learn increasingly complex and global patterns within the data. The model's architecture is consistent with well-established CNN designs by the Visual Geometry Group \citep{simonyan_very_2015}.

Figure \ref{fig:snnet_architecture} displays a block diagram of the CNN's architecture. More details on the hyperparameters in both the CNN and transformer architectures can be found in Appendix \ref{sec:appendix_architecture}. Each spectrum undergoes identical preprocessing prior to training or classification with the CNN. Following \citet{desitrip_2026}, the spectra are first shifted to the rest frame, rebinned into 1024 log-spaced wavelength bins, and have their flux scaled to the range $[0, 1]$. Measurement uncertainties enter through inverse-variance weighting. These 1-dimensional spectra arrays are then passed through four sequential convolutional blocks, each performing the following operations:
\begin{enumerate}
    \item  Conv1d: learns local features such as spectral emission/absorption lines and edges in bin-index space.
    
    \item Batch Normalization: activations are normalized to stabilize and accelerate training. This step standardizes amplitude variation between samples, which may be due to different noise levels and flux calibrations.
    
    \item Activation (ReLU): allows the network to learn non-linear relationships between spectral features and class labels.
    
    \item MaxPooling1D: downsamples the sequence, reducing computational cost and allowing the network to see more general features, such that a feature shifted slightly in wavelength is still detected.
\end{enumerate}

After each block completes, the number of filters in the Conv1D layer doubles while the data are downsampled in MaxPooling1D. This standard approach keeps the amount of information balanced across the network as the raw data are abstracted into more easily distinguishable feature maps for the CNN.

In the Flatten layer, the data are flattened into a 1D vector to be passed to the Dense layer, which combines all local features into a global representation and learns high-level patterns. Lastly, we train with dropout in the Dense layer, which randomly deactivates 40\% of neurons during each training step such that the CNN does not overfit.

\subsubsection{Training}
\label{sec:training}

For training, we utilized the simulated training subset comprising approximately 4.5 million spectra. Training used the Adam optimizer \citep{kingma_adam_2017} with a learning rate of $2.15\times10^{-4}$ and a batch size of 128, for at most 200 epochs. For each fold, about 10\% of the training spectra were set aside for early stopping: training stopped once the cross-entropy loss on these spectra had not improved for 40 consecutive epochs, and the weights from the epoch with the lowest loss were kept.

We use a supervised normalized temperature-scaled cross-entropy (NT-Xent) contrastive loss, following~\citet{khosla_supervised_2021}, as an auxiliary training objective alongside the standard cross-entropy (XE) classification loss. For a batch of $N$ spectra with learned projection embeddings $z_i$ and class labels $y_i$, the loss for anchor $i$ is

\begin{equation}
\mathcal{L}_i = -\log \frac{\sum_{p \in P(i)} \exp\left(z_i \cdot z_p / \tau\right)}{\sum_{a \neq i} \exp\left(z_i \cdot z_a / \tau\right)},
\label{eq:contrastive}
\end{equation}

where $P(i)$ is the set of other spectra in the batch sharing anchor $i$'s class label,
and $\tau$ is a temperature hyperparameter controlling how sharply the loss penalizes
dissimilar embeddings. Let $z_i$ denote the normalized projection embedding. The contrastive loss is the average over all anchors that have
at least one same-class partner in the batch:
\begin{equation}
\mathcal{L}_{\mathrm{NT\text{-}Xent}} = \frac{1}{|A|} \sum_{i \in A} \mathcal{L}_i,
\label{eq:contrastive_avg}
\end{equation}
where $A$ is the set of such anchors. This term is combined with the weighted
cross-entropy loss as
\begin{equation}
\mathcal{L}_{\mathrm{total}} = \mathcal{L}_{\mathrm{XE}} + \lambda \, \mathcal{L}_{\mathrm{NT\text{-}Xent}},
\label{eq:total_loss}
\end{equation}
with $\lambda$ controlling the relative contribution of the contrastive term.

This objective function was motivated by a specific failure mode present in both the CNN and transformer that we observed during development: when a class's training set spanned multiple supernova {subclass} templates, holding out one template and training only on the remainder produced noticeably worse classification of the held-out template's spectra, even though it belonged to the same overarching supernova class. This indicated that the classifiers were partly learning template-specific features rather than features shared across all templates of a given class. {Initial versions of the models separating supernova subclasses (such as SNe~IIn and SNe~IIP) yielded lower precision and recall than grouping supernovae into the three primary classes (SNe~Ia, SNe~II, and SNe~Ib/c) used for the final models. Consequently, we restricted our classification scheme to primary supernova types, and contrastive loss helps the models capture the full diversity of spectral templates within each class.} The contrastive term acts directly on the learned latent representation, explicitly pulling embeddings of same-class spectra together regardless of which template generated them. This encourages the network to associate different templates of the same class with one another rather than treating each template as effectively its own subclass.

\subsection{Tokenized Transformer Model}
\label{sec:transformer}
\subsubsection{Architecture}
\label{sec:tarchitecture}

\begin{figure*}[ht]
\centering
\includegraphics[width=\textwidth]{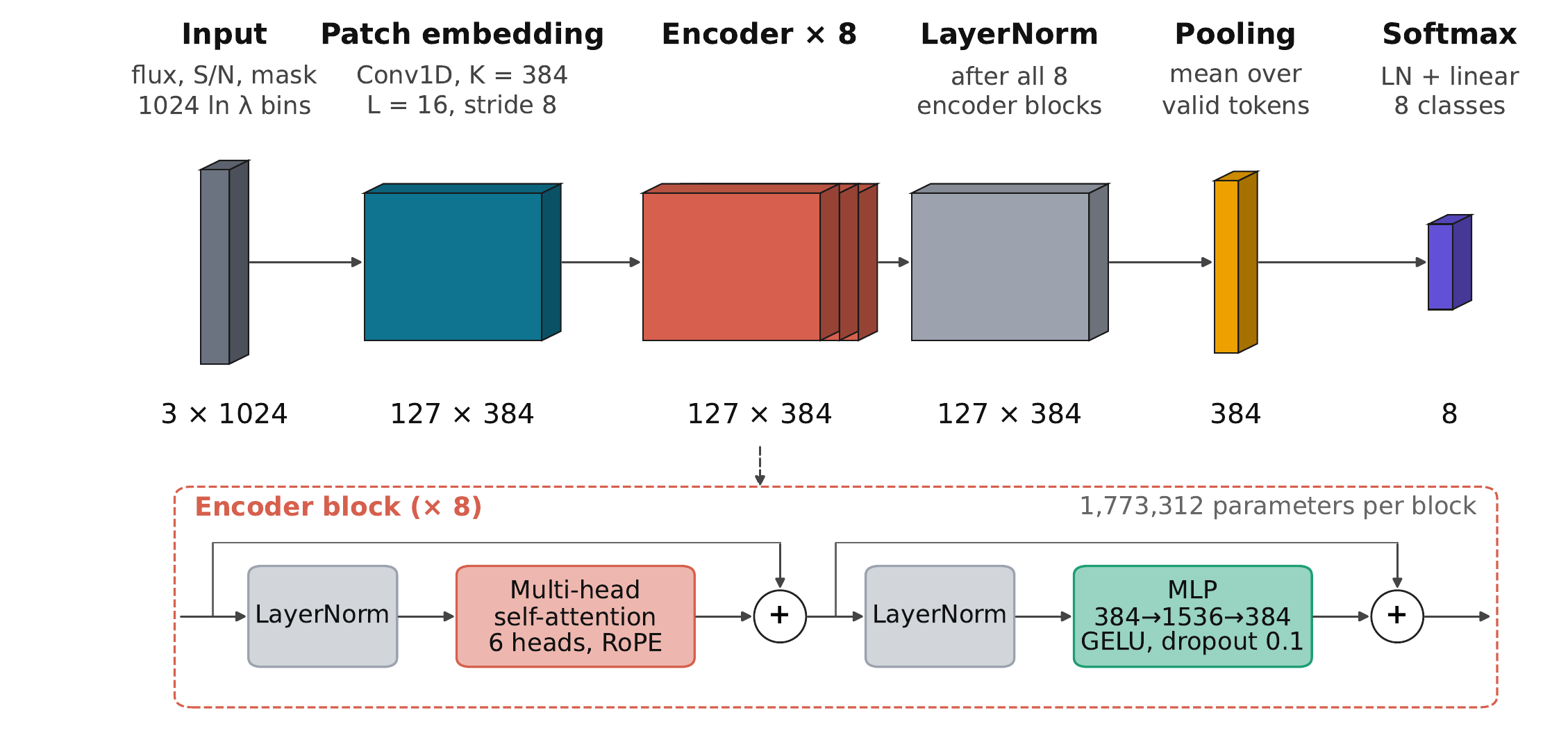}
\caption{{Diagram of the transformer's architecture featuring a zoomed-in view of the repeated encoder block structure. The layer normalization after the last encoder block is separate from the two inside each block, and has its own learned parameters. The height of each slab represents the vector length while the width represents the number of channels. The slanted faces are for visualization purposes only.}}
\label{fig:transformer_architecture}
\end{figure*}

In order to improve methodology on spectral classification, and to derive a redshift-invariant method to classify spectra, we developed a transformer encoder classifier \citep{vaswani_attention_2017}. This model operates within the observed frame and works by dividing each spectrum into overlapping wavelength patches, or tokens. The token-based representation of a spectrum follows previous vision transformer methods and is intended to better capture the various features of a spectrum \citep{dosovitskiy_image_2020}. We summarize the architecture of our transformer model in Table~\ref{tab:transformer_architecture}. {Figure \ref{fig:transformer_architecture} displays a block diagram of the transformer's architecture.}

We resample each spectrum into 1024 bins uniformly in $\ln\lambda$ from $\lambda=3600$\,\AA\ to 9800\,\AA. For our model inputs, we follow the spectral tokenization approach of \citet{shen_universal_2025}. The input consists of three channels: the normalized flux, $\mathrm{arcsinh}(F/\mathrm{median}|F|)$; the signal-to-noise ratio, $\mathrm{arcsinh}(F/\sigma)$, where $\sigma$ is the flux uncertainty; and a binary mask indicating unflagged bins. We invoke the arcsinh transformation as it compresses the dynamic range of stronger features within the spectrum (such as galaxy lines) while remaining approximately linear near zero.

The model begins with a one-dimensional convolution with 384 filters, a kernel length of 16 bins, and a stride of 8 bins, converting the input into 127 tokens, each represented by 384 values. This patch method allows each patch to span roughly $4700$\,km\,s$^{-1}$. We use these broad patches so that the uniquely broadened line features of SN, KN, and TDE spectra are properly recognized and triaged by the transformer model. Adjacent patches overlap by half their width, reducing binning errors that would otherwise occur when a spectral feature falls close to a patch boundary.

The 127 tokens pass through eight encoder blocks, with each containing a multihead self-attention layer and a two-layer feed-forward network. The self-attention is essential to letting the model relate the multiple features of a spectrum from tokens of adjacent and distant patches. We use six attention heads, each with 64 dimensions. The feed-forward network expands each token from 384 to 1536 values before returning to 384, with a Gaussian error linear unit activation \citep[GELU;][]{hendrycks_gaussian_2016} and a dropout rate of $0.1$. Layer normalization \citep{lei_ba_layer_2016} is applied before both the attention and feed-forward layers \citep{xiong_layer_2020}. A residual connection then adds the input of each of these layers to its output.

To encode the separation between spectral features, we utilize rotary position embeddings \citep[RoPE;][]{su_roformer_2021}. RoPE is essential to the redshift-invariant capabilities of the models, as it allows information to be determined by the relative separation between tokens. On a log-based wavelength grid,
\begin{equation}
    \ln\lambda_{\mathrm{obs}} = \ln\lambda_{\mathrm{rest}} + \ln(1+z),
\end{equation}
the redshift is a uniform translation, and each bin is independent of the observed redshift. {Here $\lambda_{\mathrm{obs}}$ is the observed wavelength, $\lambda_{\mathrm{rest}}$ is the rest-frame wavelength, and $z$ is the redshift.} 

While relative tokenization ensures redshift invariance, the model's performance is limited to the DESI-observable redshift range of the training data, leaving the model unexposed to UV features in high-redshift transients.
Due to our low-redshift training sample, we note that the redshift invariance applies only to transients observable to DESI at low $z$. Applying the model to a high-redshift transient would result in a poor classification due to the presence of UV features not included during training. For example, at $z=1$ the characteristic silicon line of SN Ia would fall out of range. At $z=0.5$ the $\mathrm{H}\alpha$ line would also be shifted out of range. Modeling UV features in supernovae has proven difficult due to the lack of data available in that wavelength range.

After a final layer normalization, the valid tokens are averaged to produce a 384-dimensional representation of the spectrum. These parameters then pass through another layer normalization and a fully-connected layer with softmax activation. This final layer produces the probabilities for the eight unique classes.

\subsubsection{Training}
\label{sec:ttraining}

We pretrained the encoder on repeat DESI observations using a contrastive learning objective \citep{chen_simple_2020}. Pretraining is self-supervised and uses only real spectra from \texttt{matterhorn}. No class labels, templates or redshifts are used in pretraining. The pretraining sample comprises 5,388,022 spectra of 2,652,912 objects that were observed in more than one survey or program (Table~\ref{tab:pretrain_counts}). We formed positive pairs from two observations of the same object and used the NT-Xent loss to bring their representations closer together in a 128-dimensional projection space. This practice reduces sensitivity to differences in noise and therefore makes the model less sensitive to observing conditions and exposure time. We pretrained two encoders with NT-Xent temperatures of $\tau=0.1$ and $\tau=0.2$ and used them to initialize alternating members of the ensemble described below. We then fine-tuned the encoder on the labeled training set of Section~\ref{sec:tdata}, which consists of simulated transients and real galaxy, quasar and star spectra, using XE loss with class weights proportional to $n_c^{-1/2}$, where $n_c$ is the number of training spectra in each class. Using the AdamW optimizer \citep{loshchilov_decoupled_2017} with a batch size of 512, a weight decay of 0.05, and gradients clipped to unit norm, we trained each model for six epochs. The learning rate increased to $3\times10^{-4}$ over the first 5\% of training before following a cosine decay \citep{loshchilov_sgdr_2016}.

\begin{deluxetable}{lrr}
\tablecaption{Composition of the transformer pretraining sample: real DESI \texttt{matterhorn} spectra of objects observed in more than one survey or program. No labels were used in pretraining; the Redrock spectral types are listed only to describe the sample. \label{tab:pretrain_counts}}
\tablehead{\colhead{} & \colhead{Spectra} & \colhead{Fraction}}
\startdata
\multicolumn{3}{l}{\textit{By Redrock spectral type}} \\
GALAXY & 3,688,533 & 68.5\% \\
STAR   & 1,221,383 & 22.7\% \\
QSO    &   478,106 &  8.9\% \\
\hline
\multicolumn{3}{l}{\textit{By survey and program}} \\
Main, bright & 2,099,325 & 39.0\% \\
Main, dark   & 2,226,229 & 41.3\% \\
SV1--SV3, bright & 465,172 & 8.6\% \\
SV1--SV3, dark   & 597,296 & 11.1\% \\
\hline
Total & 5,388,022 & \\
\enddata
\tablecomments{The sample contains 2,652,912 distinct objects.}
\end{deluxetable}

In order to improve the robustness of the redshift invariance, we shifted each spectrum by up to $\pm200$ wavelength bins. Due to the higher effective exposure time of quasars compared to other DESI targets, the noise level of each spectrum was enough to predict class. To prevent the model from training on noise level, we also added noise to each spectrum until it matched an effective exposure {time} drawn at random from the training set.

To further reduce dependence on redshift, we attached an auxiliary network that predicted redshift from the pooled spectral representation through a gradient-reversal layer \citep{csurka_domain-adversarial_2017, louppe_pivot_2017}. While this network learned to predict redshift, the reversed gradient encouraged the encoder to suppress information useful for that prediction; its strength was ramped from zero to 0.3 over the first 20\% of training. {The auxiliary network provides a metric for how well the encoder suppresses redshift. A high error rate from the auxiliary network means that there is little, if any, redshift information being passed to the transformer as input for classifications.} Across the five folds, the auxiliary network's mean squared error on the standardized redshift stayed between 0.64 and 2.1, comparable to or above the variance of the redshifts themselves, indicating that the pooled representation retains little redshift information. {This helps build the transformer's redshift-invariant capabilities, which will allow it to perform in cases where redshift fits from \texttt{redrock} fail.} We discarded the auxiliary network after training, so classification does not require a redshift measurement. {The auxiliary network could also be adapted to provide independent redshift estimates that could be compared with \texttt{redrock}. We, however, use the network exclusively as a training mechanism to discourage the transformer from encoding redshift information.} We trained five models using five-fold cross-validation \citep{kohavi_crossval}, grouping simulated spectra by host galaxy to prevent the same host from appearing in both training and validation within a fold. For each model, we retained the checkpoint with the highest macro-averaged F1-score on the validation spectra at $z \le 0.5$, the redshift range spanned by the simulated transients, so that easily separated high-redshift quasars do not inflate the score. The final class scores were obtained by taking the median of the five models' predicted probabilities for each class.

\begin{figure*}[t]
\centering
\begin{subfigure}[t]{0.48\textwidth}
  \centering
  \includegraphics[width=\linewidth]{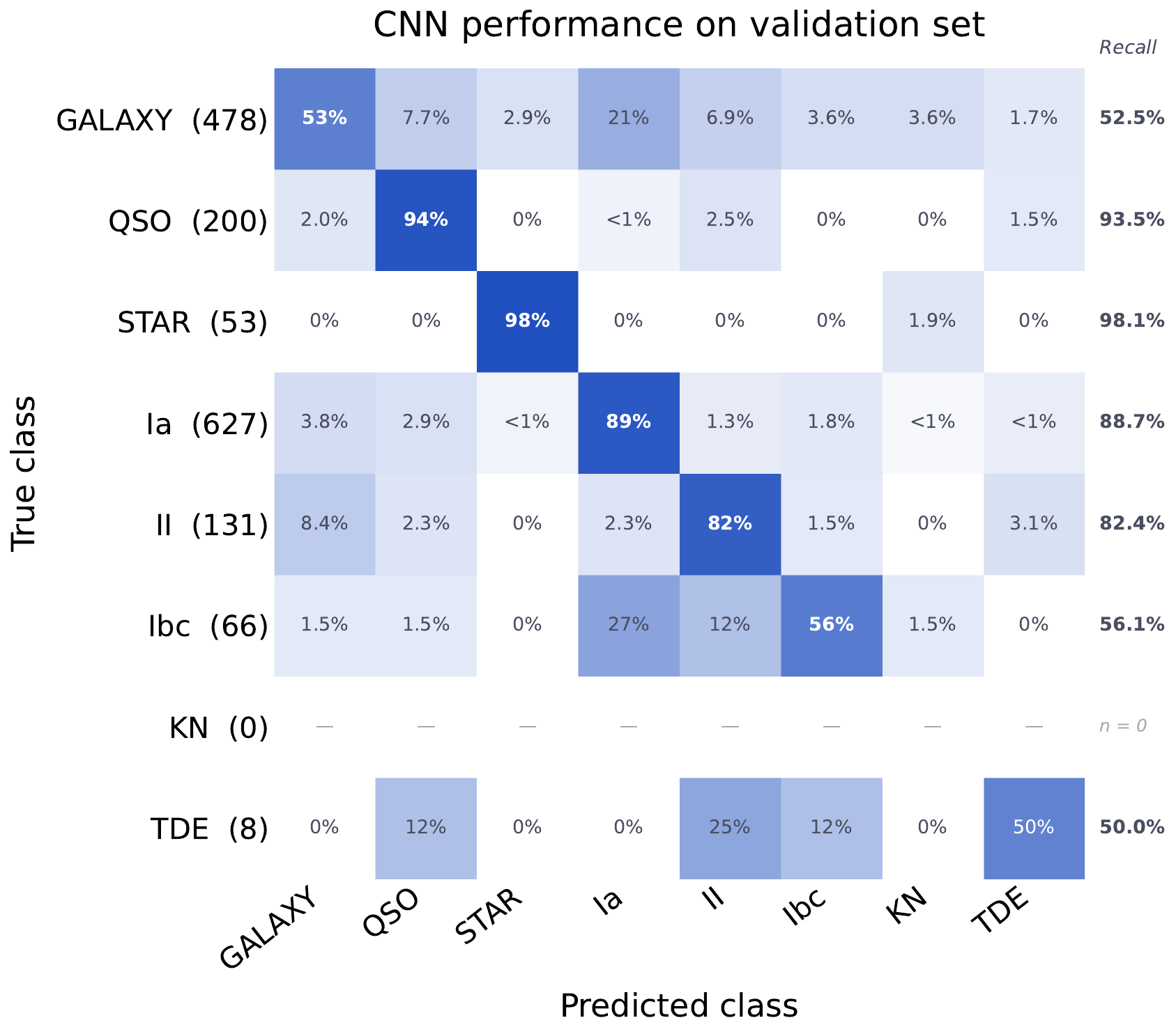}
  \caption{CNN, validation set}
  \label{fig:confusion_matrix_validation}
\end{subfigure}\hfill
\begin{subfigure}[t]{0.48\textwidth}
  \centering
  \includegraphics[width=\linewidth]{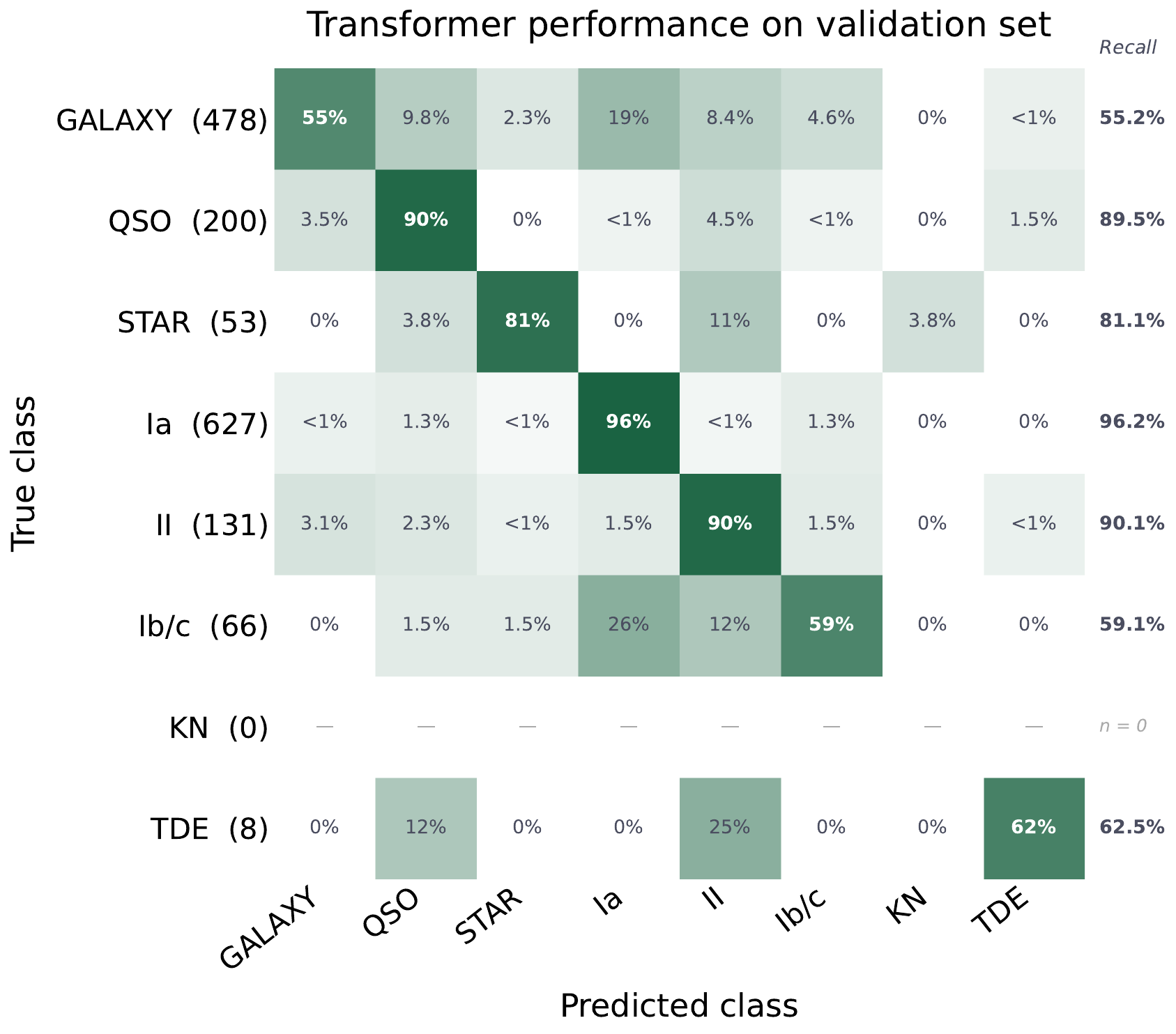}
  \caption{Transformer, validation set}
  \label{fig:transformer_confusion_matrix_validation}
\end{subfigure}

\vspace{1em}
\begin{subfigure}[t]{0.48\textwidth}
  \centering
  \includegraphics[width=\linewidth]{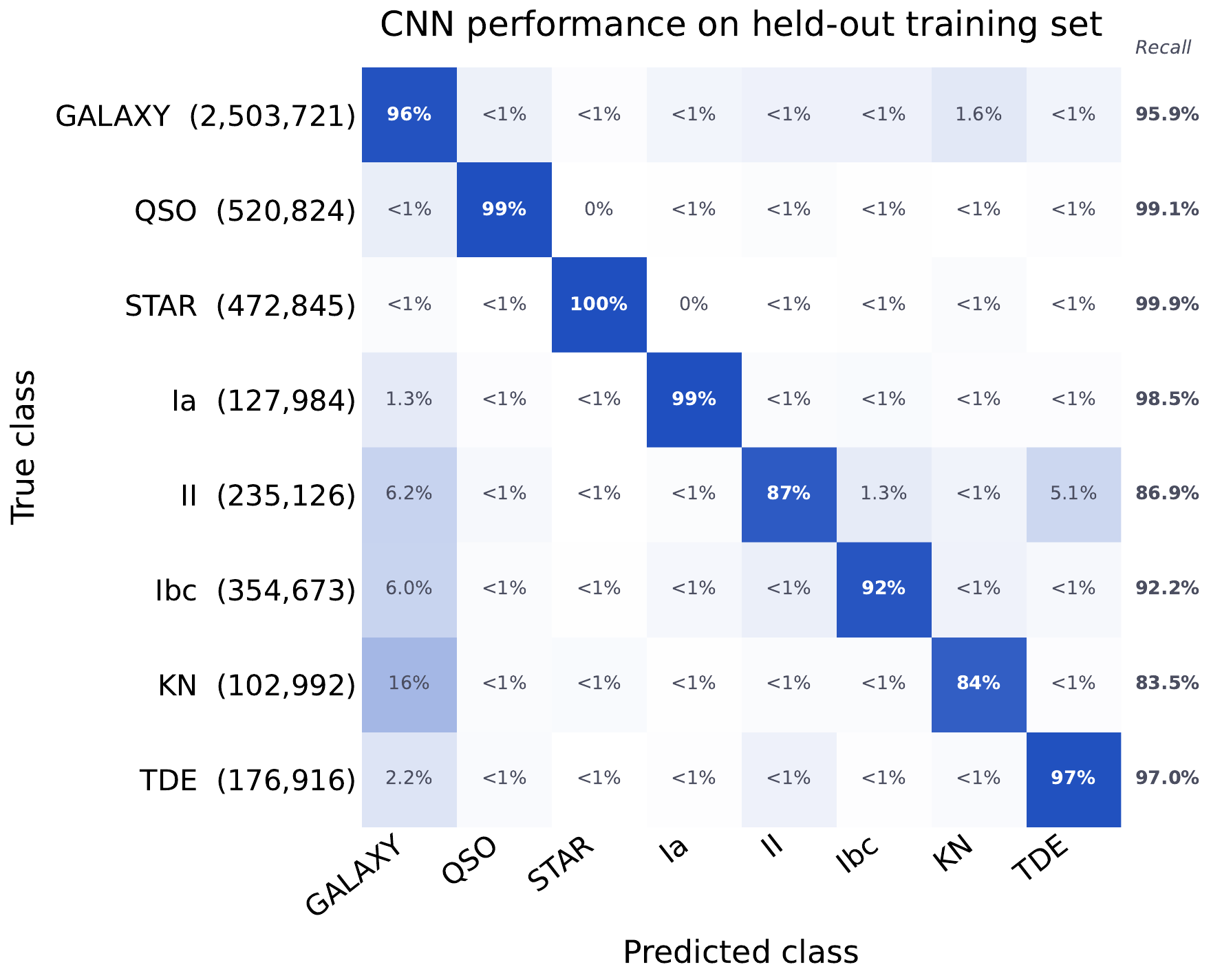}
  \caption{CNN, held-out training data}
  \label{fig:confusion_matrix_train_test}
\end{subfigure}\hfill
\begin{subfigure}[t]{0.48\textwidth}
  \centering
  \includegraphics[width=\linewidth]{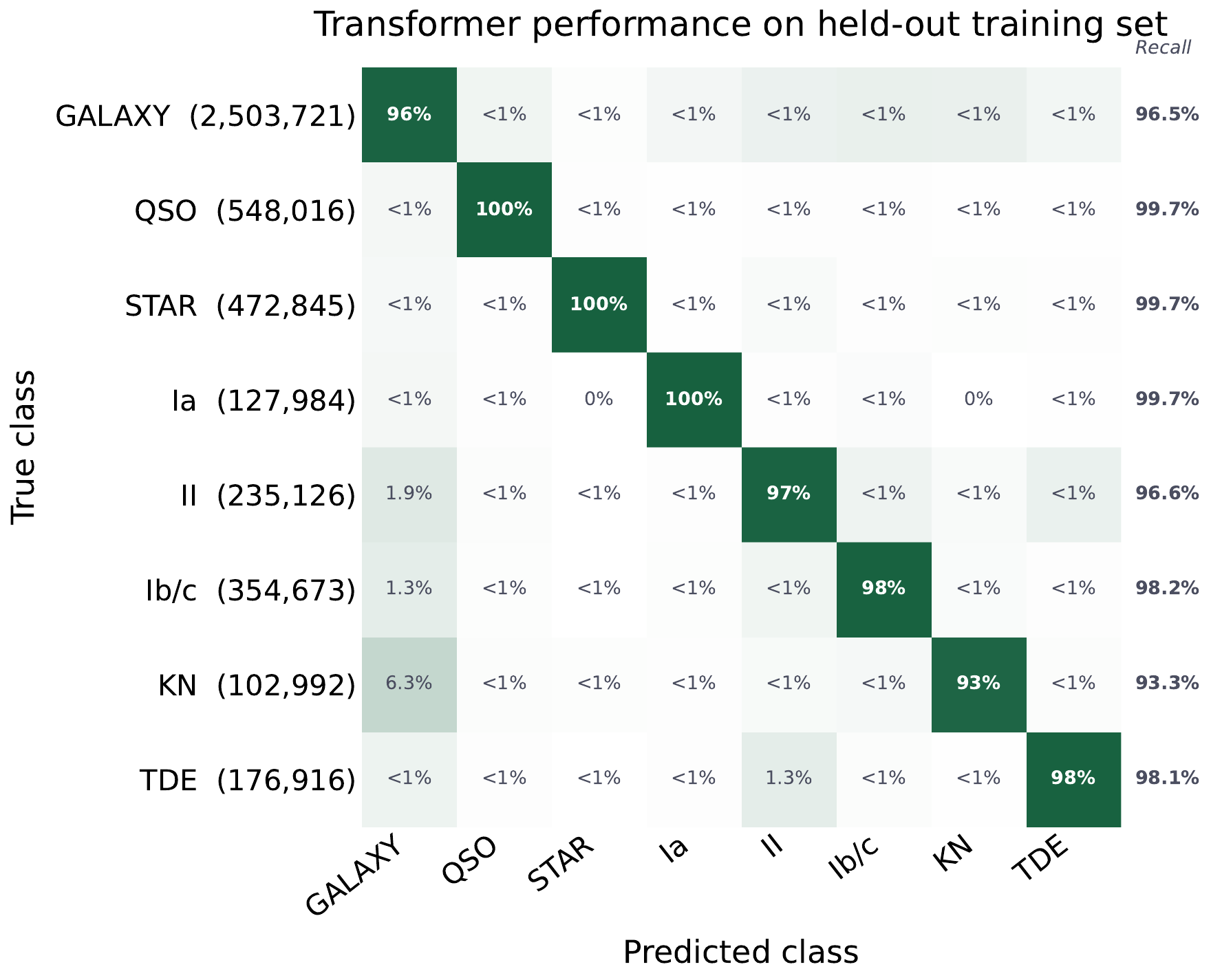}
  \caption{Transformer, held-out training data}
  \label{fig:transformer_confusion_matrix_train_test}
\end{subfigure}
\caption{Confusion matrices for the CNN (left) and the transformer (right). Top row: performance on the validation set of real DESI spectra, showing the median performance of all five folds. Bottom row: performance on simulated spectra held out during cross-validation, with each spectrum scored by the one fold model that did not train on it.}
\label{fig:confusion_matrices}
\end{figure*}

\section{Results}
\label{sec:results}

\subsection{Model Performance}
After training with five-fold cross-validation, both classifiers were evaluated on the same validation set of 1,563 real DESI spectra, including 832 active transients (excluding QSOs) described in Section~\ref{sec:vdata}. Figures \ref{fig:confusion_matrix_validation} and \ref{fig:transformer_confusion_matrix_validation} plot the confusion matrices for the CNN and transformer, respectively, using the median of the five folds. Classifications are assigned using $P_{\mathrm{max}}$, the maximum predicted probability, without imposing a minimum probability threshold. Tables~\ref{tab:performance_metrics_simulated} and~\ref{tab:performance_metrics} in Appendix~\ref{sec:appendix_metrics} display the per-class precision, recall, and F1-scores for each model on the training and validation sets.

Compared to the CNN, the transformer consistently finds higher recall across all transient classes, especially for SN Ia, where it has a recall of 96.2\% versus the CNN's recall of 89\%. This demonstrates the advantage of the transformer's architecture, which leverages attention along with redshift invariance. The presence of a bright transient can cause redshift failures in DESI's \verb|redrock| spectroscopic pipeline, interfering with rest-frame shifting such that the spectrum is partially or completely shifted outside the CNN's wavelength range ($2500~\text{\AA}\text{ to }9500~\text{\AA}$). In contrast, the tokenized transformer's ability to capture relative feature positions enables it to produce reliable classifications without depending on \textit{a priori} redshift measurements.

Both models yield relatively low recall rates for galaxies. After a brief inspection of some of the false positives labeled as galaxies, we noticed that there were some host-dominated spectra in the validation set containing faint transient lines that are virtually undetectable by eye. By category, 27.9\% of SN Ia, 28.9\% of SN II, and 24.6\% of SN Ib/c found in the \texttt{matterhorn} dataset had real faint or noisy transient lines. Consequently, a late-stage faint transient may be correctly identified by the classifier, yet remain visually indistinguishable from a pure host galaxy.

Additionally, both models exhibit much better classification accuracy when applied to a held-out set of training data versus the validation set entirely made of real DESI spectra. The decrease in recall observed when withholding templates within a supernova class during training (Section~\ref{sec:training}) suggests that this discrepancy may be due to the training set's limited template coverage within each class. Figures \ref{fig:confusion_matrix_train_test} and \ref{fig:transformer_confusion_matrix_train_test} show the confusion matrices when both models are validated on the same held-out set of training data. Across classes, both models have recall and precision rates of almost unity (except for KN) on the held-out training data. On the validation set of real DESI spectra, recall and precision rates drop across all classes.

\begin{figure*}[ht]
\centering
\includegraphics[width=0.8\textwidth]{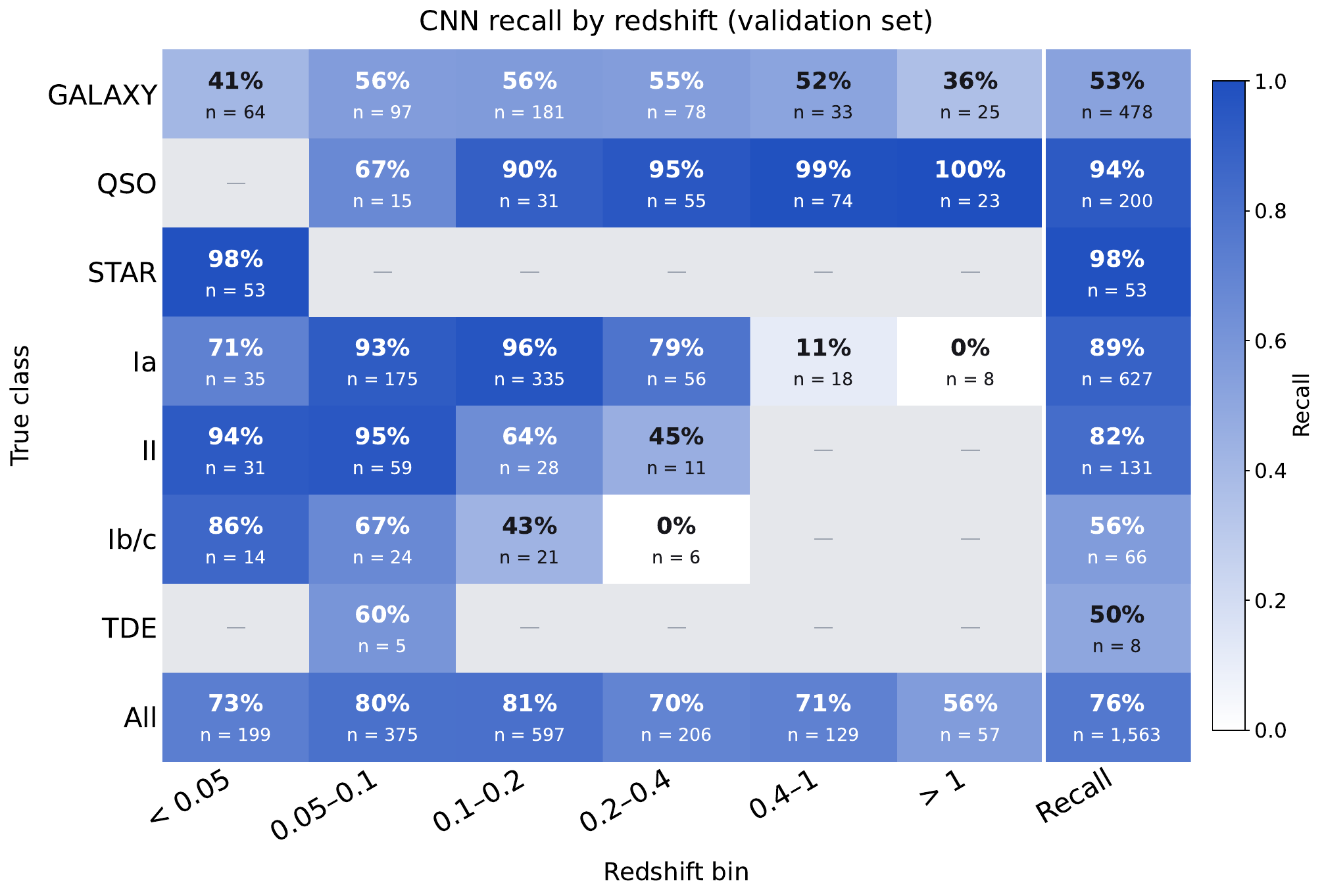}
\caption{Heatmap showing how the CNN's recall varies across redshift and class. The redshift bins were chosen to follow the redshift distribution of the validation data, which is concentrated among lower values. Bins with fewer than 5 spectra are greyed out but are included in the ``Recall'' column and the ``All'' row.}
\label{fig:cnn_recall_vs_redshift}
\end{figure*}

\begin{figure*}[ht]
\centering
\includegraphics[width=0.8\textwidth]{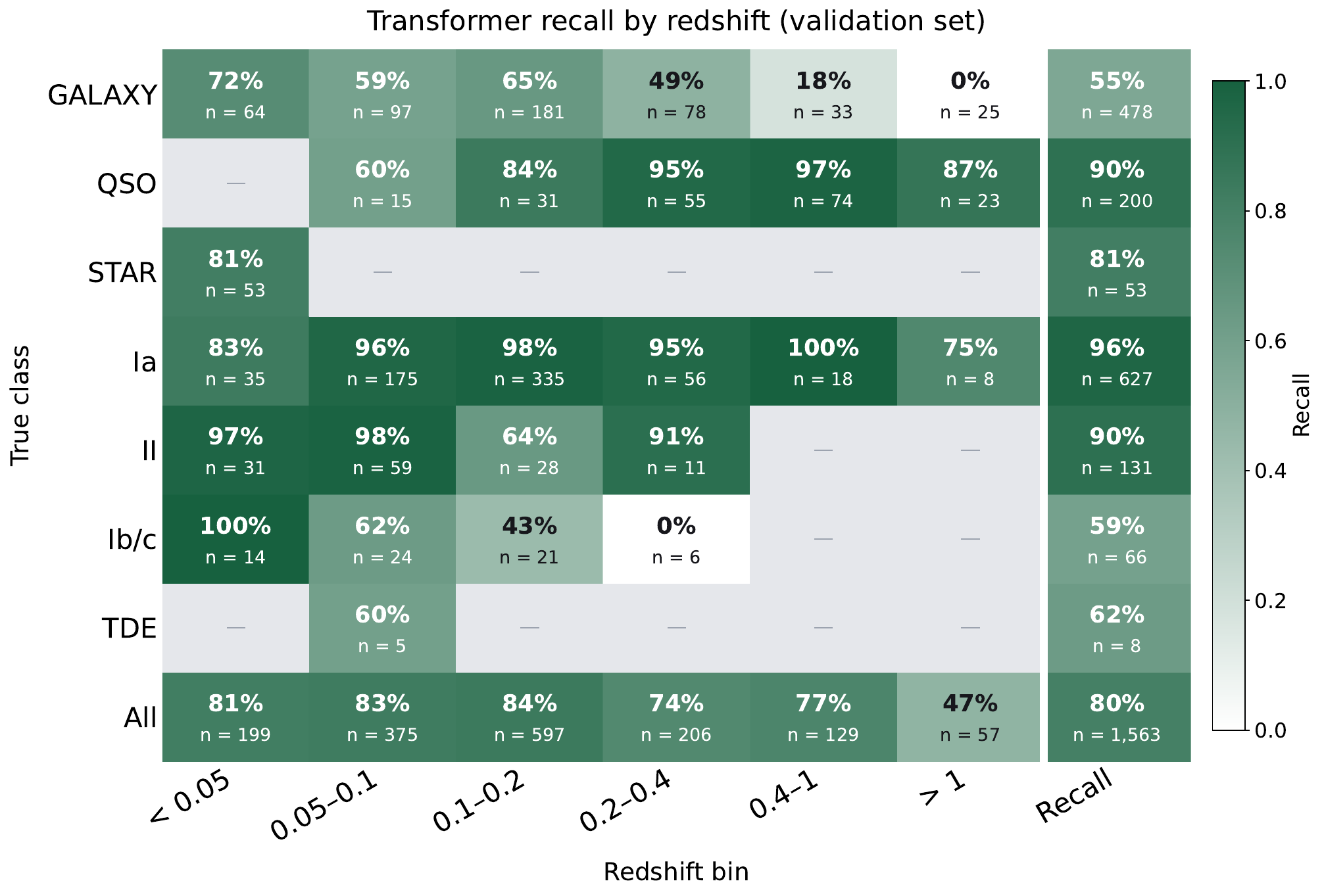}
\caption{Heatmap showing how the transformer's recall varies across redshift and class. The redshift bins were chosen to follow the redshift distribution of the validation data, which is concentrated among lower values. Bins with fewer than 5 spectra are greyed out but are included in the ``Recall'' column and the ``All'' row.}
\label{fig:transformer_recall_vs_redshift}
\end{figure*}

Figures~\ref{fig:cnn_recall_vs_redshift} and~\ref{fig:transformer_recall_vs_redshift} show how each model's performance varies with redshift. Both models perform worst in the highest redshift bin ($z > 1$), where the CNN recovers $56\%$ of spectra and the transformer $47\%$. The CNN's advantage there comes from its higher performance on quasars and galaxies. However, the CNN recovers none of the eight SNe~Ia at $z > 1$, whereas the transformer recovers $75\%$. This suggests that while the transformer holds some redshift-invariant advantages over the CNN, high redshifts still present a challenge for both models. Additionally, the transformer's higher recall across lower-redshift bins relative to the CNN also points to the benefit of its attention-based architecture. The effects of architectural differences can also be seen in Appendix~\ref{sec:appendix_top_specs} (Figures~\ref{fig:cnn_top2_a}--\ref{fig:trans_top2_b}), where the highest probability stars classified by each model differ from each other. The CNN performs most confidently on stars with a clear blackbody continuum while the transformer performs most confidently on M-type stars. This highlights how the CNN's \texttt{BatchNorm} layer might be able to better distinguish continuum differences among classes while the transformer's \texttt{LayerNorm} layer picks out M-type stars since they have the most distinct features of the STAR class.

\begin{figure*}[!t]
\centering
\begin{subfigure}[t]{0.42\textwidth}
  \centering
  \includegraphics[width=\linewidth]{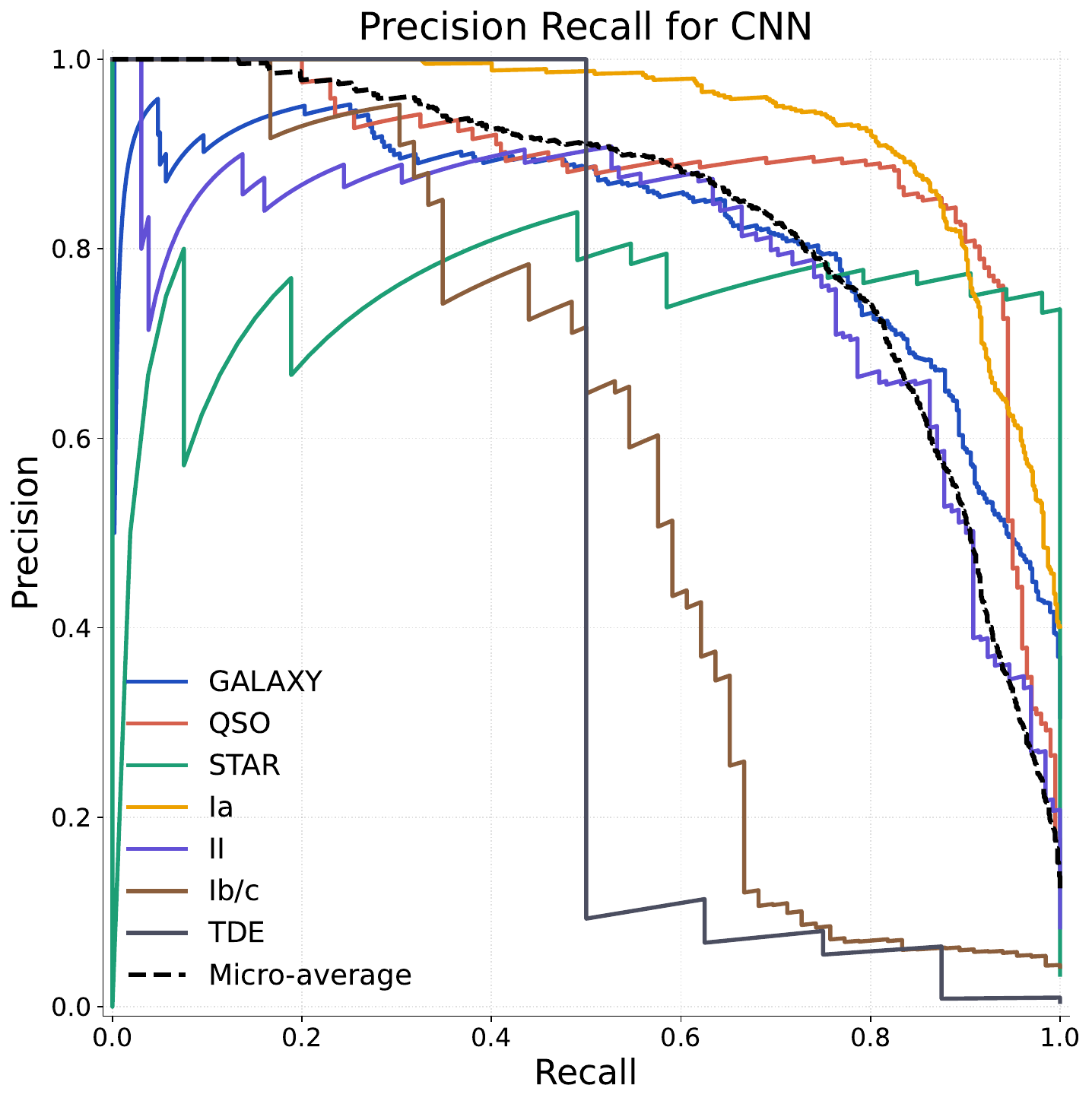}
  \caption{CNN, precision-recall}
  \label{fig:precision_recall}
\end{subfigure}\hfill
\begin{subfigure}[t]{0.42\textwidth}
  \centering
  \includegraphics[width=\linewidth]{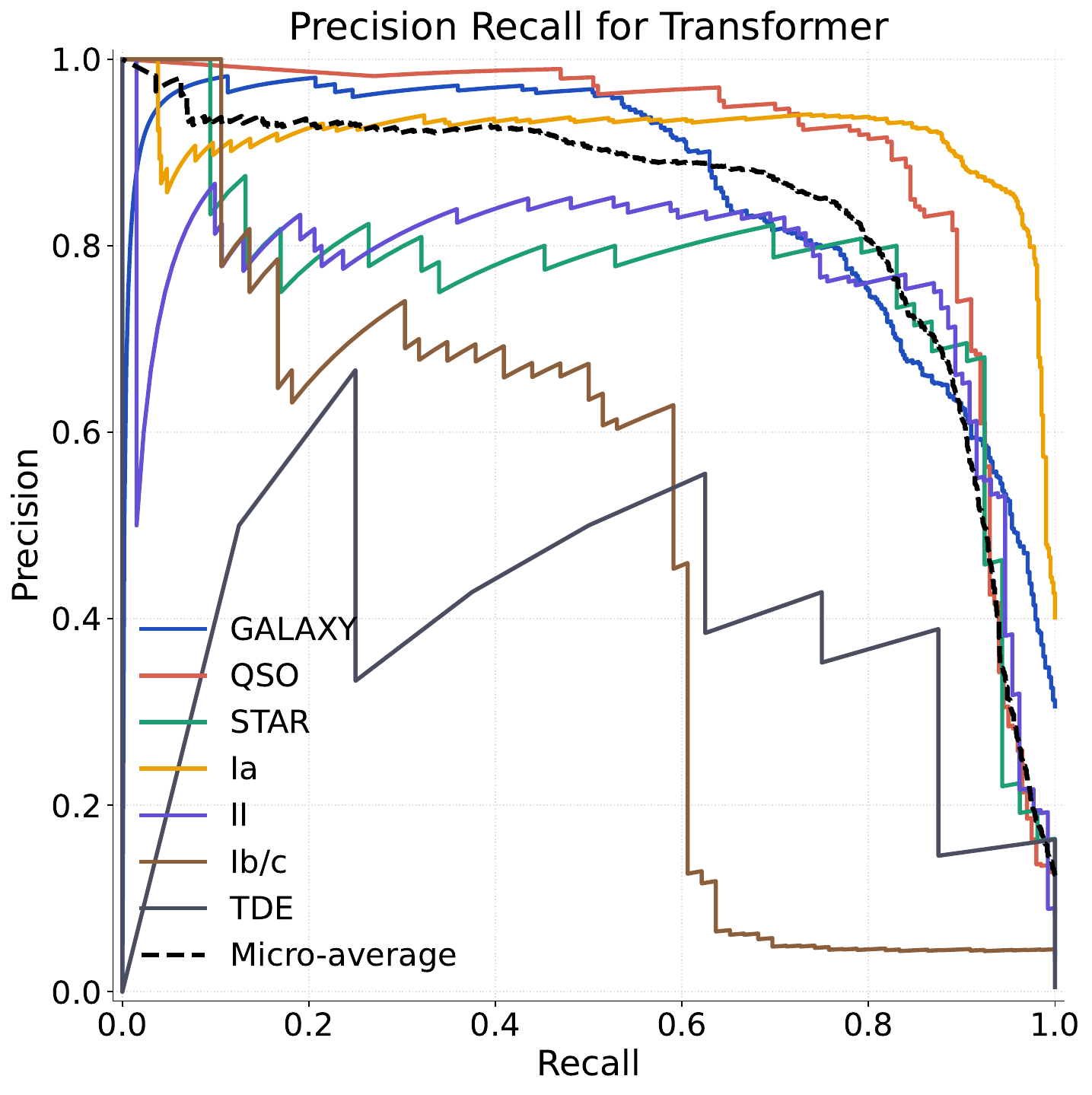}
  \caption{Transformer, precision-recall}
  \label{fig:transformer_precision_recall}
\end{subfigure}

\vspace{0.5em}

\begin{subfigure}[t]{0.42\textwidth}
  \centering
  \includegraphics[width=\linewidth]{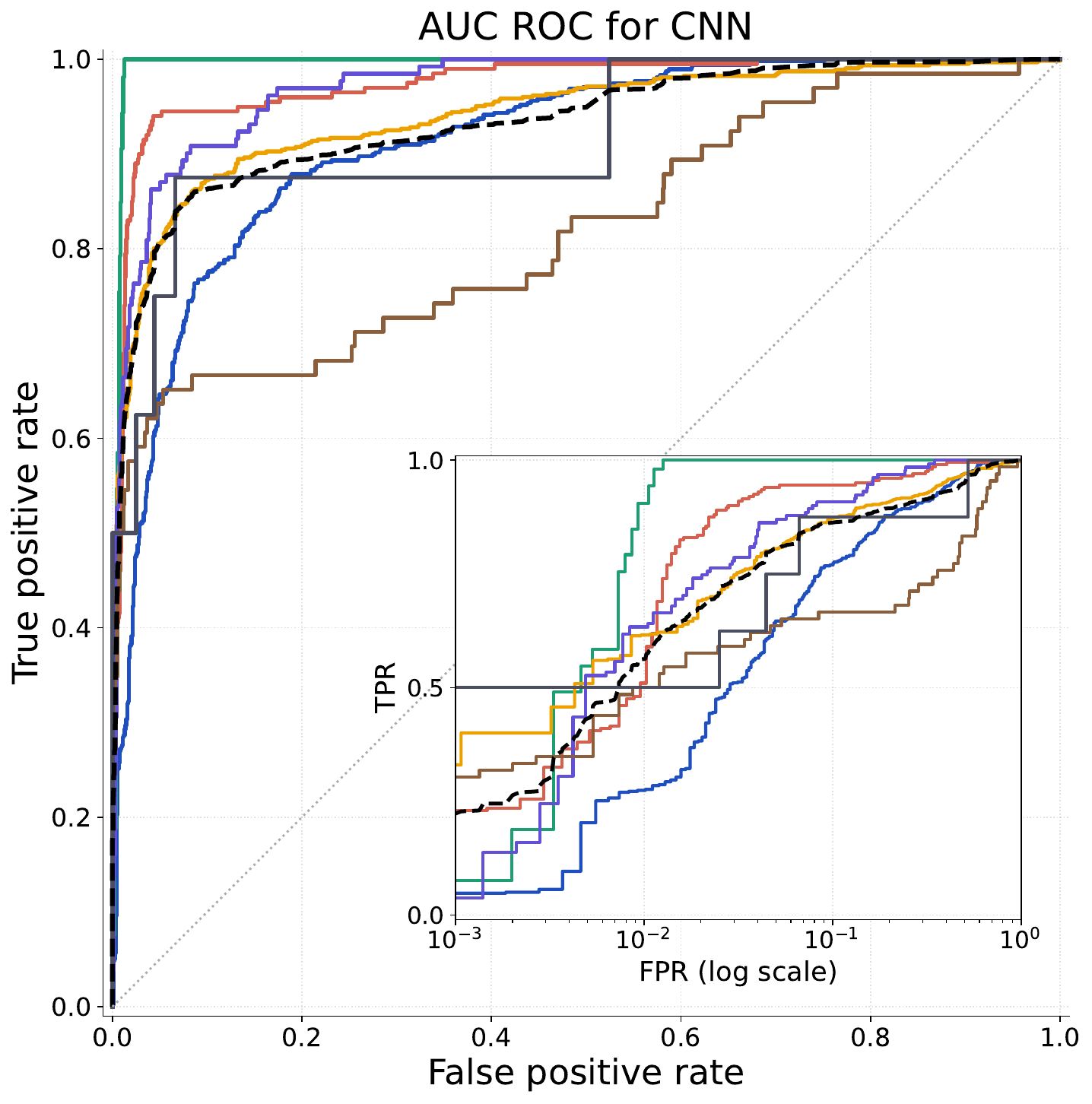}
  \caption{CNN, ROC-AUC}
  \label{fig:cnn_roc_auc_inset}
\end{subfigure}\hfill
\begin{subfigure}[t]{0.42\textwidth}
  \centering
  \includegraphics[width=\linewidth]{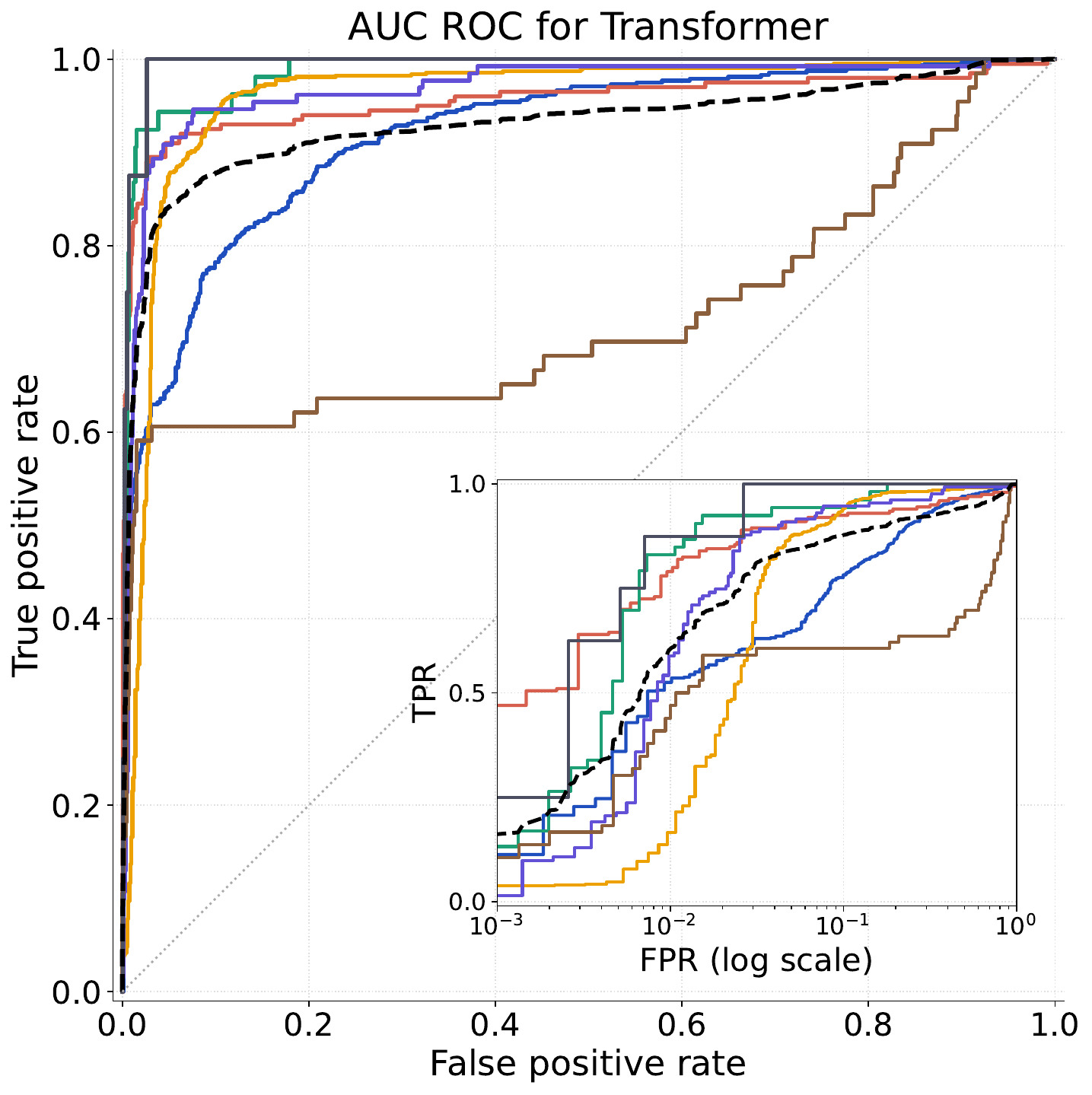}
  \caption{Transformer, ROC-AUC}
  \label{fig:transformer_roc_auc_inset}
\end{subfigure}
\caption{Precision-recall (top) and ROC-AUC (bottom) curves for the CNN (left) and the transformer (right) on the validation set. The grey line in the ROC panels has a slope of unity, representing a classifier that guesses the labels at random, where the true positive rate equals the false positive rate at every threshold.}
\label{fig:pr_roc}
\end{figure*}

Figures~\ref{fig:cnn_roc_auc_inset} and \ref{fig:transformer_roc_auc_inset} display the receiver operating characteristic curve (ROC) and area under the curve (AUC) for the CNN and transformer, respectively. Inset plots on semi-log scales are included to better illustrate differences across classes. The ROC curve plots the true positive rate against false positive rate as the decision threshold varies, along with its associated AUC, where 1.0 indicates perfect class separation and 0.5 indicates performance no better than chance. Since several classes (e.g., KN and TDE) are underrepresented in the validation set, we also report precision-recall curves, which are more sensitive to performance on rare positive classes and directly show the trade-off between correctly identifying true positives and minimizing false alarms \citep{davis_relationship_2006}. These are plotted in Figures \ref{fig:precision_recall} and \ref{fig:transformer_precision_recall}. Table \ref{tab:performance_metrics} displays the exact precision, recall, and F1-score values across each class in a side-by-side comparison of the two models. Table~\ref{tab:auc_ap} lists the ROC AUC and average precision for each class.

\begin{deluxetable}{l c c c c}
\caption{ROC AUC and Average Precision (AP) by Class}
\label{tab:auc_ap}
\tablehead{
\colhead{} & \multicolumn{2}{c}{ROC AUC} & \multicolumn{2}{c}{AP} \\
\cline{2-3} \cline{4-5}
\colhead{Class} & \colhead{Transformer} & \colhead{CNN} & \colhead{Transformer} & \colhead{CNN}
}
\startdata
GALAXY  & 0.920 & 0.914 & 0.859 & 0.823 \\
QSO     & 0.955 & 0.975 & 0.901 & 0.885 \\
STAR    & 0.987 & 0.995 & 0.769 & 0.759 \\
SN Ia   & 0.960 & 0.941 & 0.917 & 0.936 \\
SN II   & 0.968 & 0.971 & 0.770 & 0.785 \\
SN Ib/c & 0.725 & 0.820 & 0.468 & 0.557 \\
KN      & --    & --    & --    & --    \\
TDE     & 0.994 & 0.918 & 0.454 & 0.533 \\
\hline
Macro Avg & 0.930 & 0.934 & -- & -- \\
Micro Avg & --    & --    & 0.837 & 0.833 \\
\enddata
\end{deluxetable}
\subsection{Transient Classifications in DESI DR3}
\label{sec:classifications}

\begin{figure*}[t]
\centering
\includegraphics[width=\textwidth]{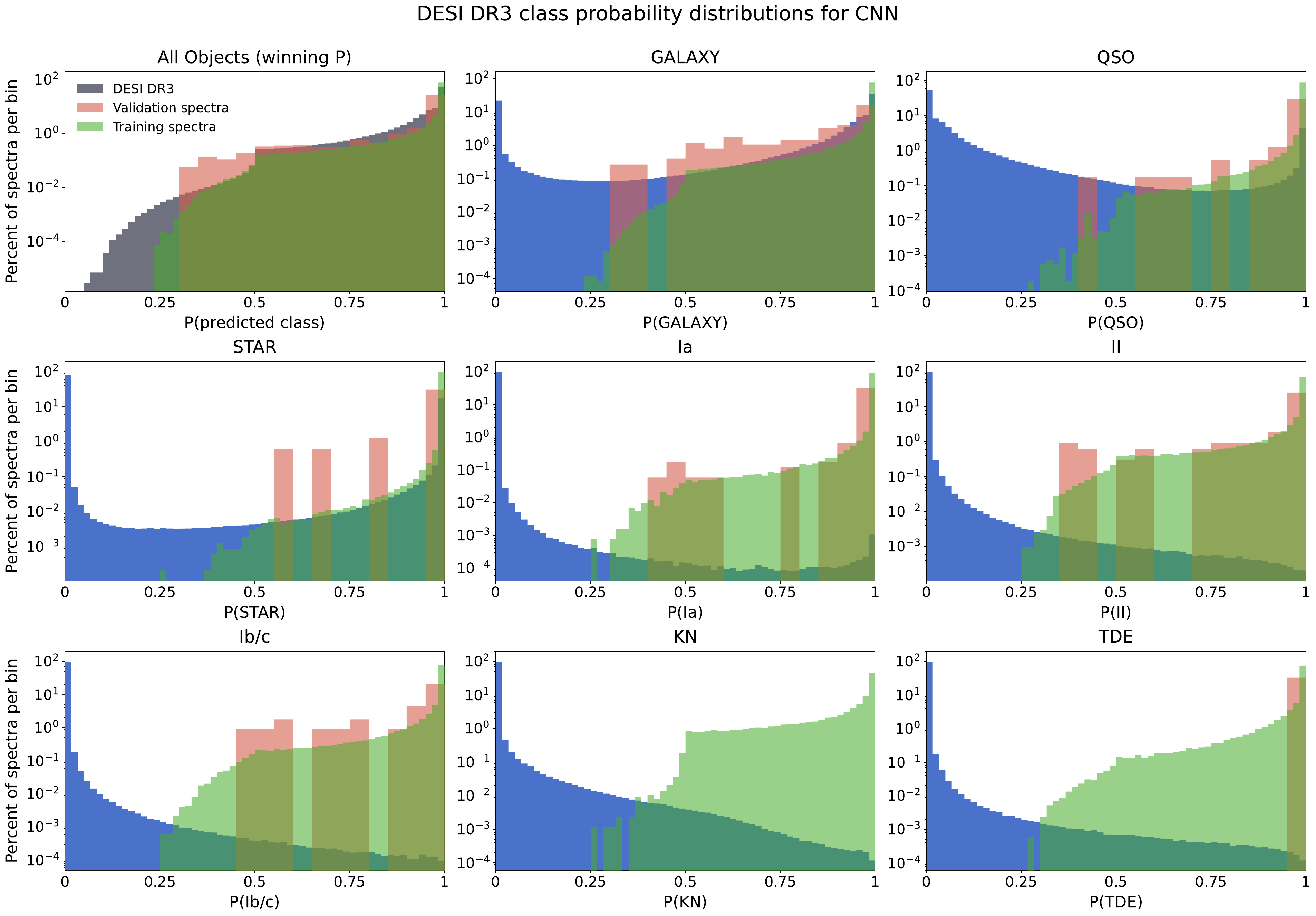}
\caption{Class probability distributions of all spectra in \texttt{matterhorn} classified by the CNN. Each subplot displays the confidence score distribution for \texttt{matterhorn} spectra (blue) as well as the confidence score distribution for correctly classified spectra from the validation (red) and training (green) sets.}
\label{fig:ensemble_probability_distributions}
\end{figure*}

\begin{figure*}[t]
\centering
\includegraphics[width=\textwidth]{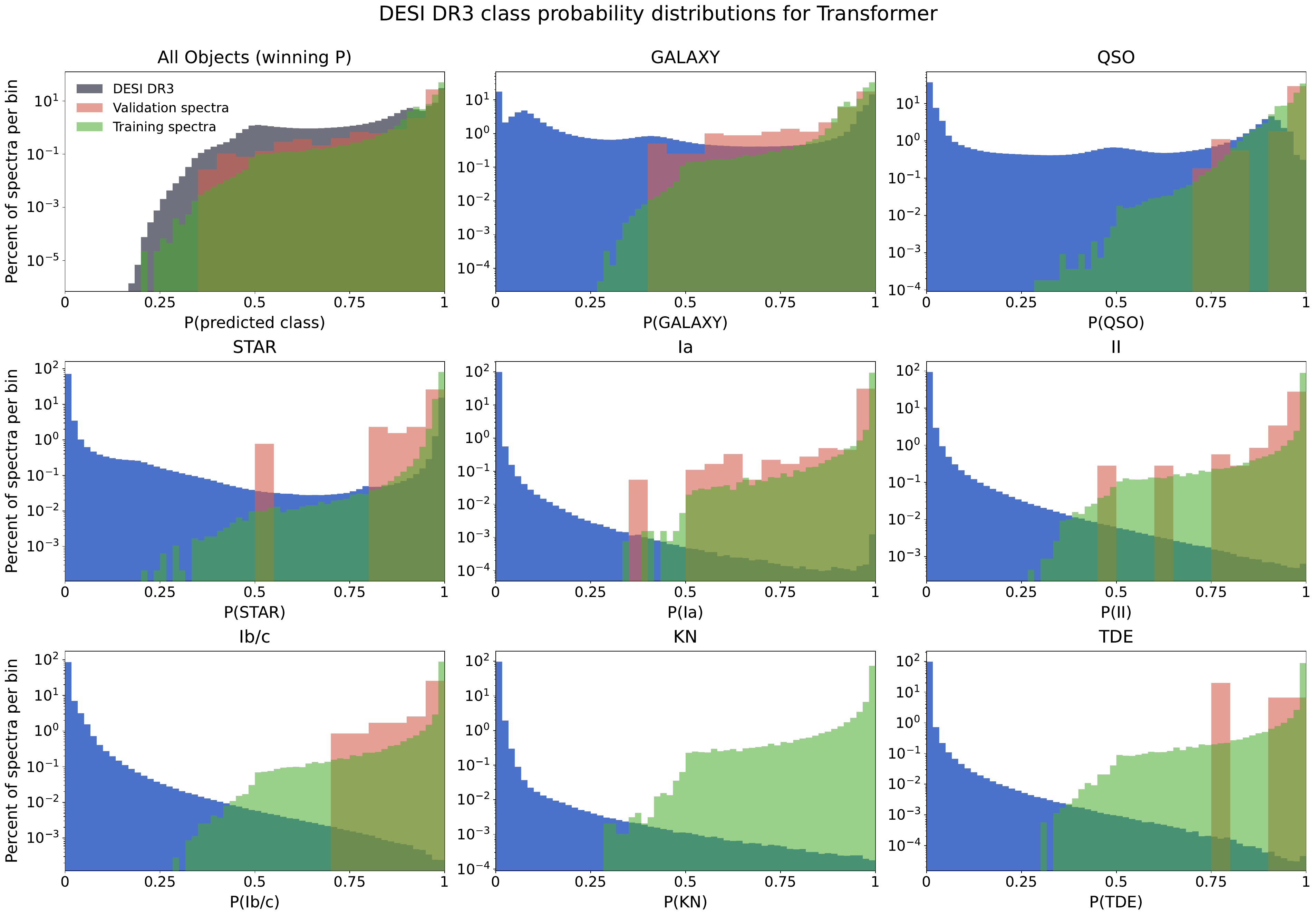}
\caption{Class probability distributions of all spectra in \texttt{matterhorn} classified by the transformer.}
\label{fig:transformer_probability_distributions}
\end{figure*}

We applied both classifiers to the $72\text{~million}$ spectra in \texttt{matterhorn}. Table~\ref{tab:dr3_summary} summarizes the number of spectra found in each class. The confidence score distributions for each model, separated by class, are shown in Figures \ref{fig:ensemble_probability_distributions} and \ref{fig:transformer_probability_distributions} for the CNN and transformer, respectively. {These plots show that both models assign an almost uniform distribution of class probabilities from $0.5<P<0.9$ and that applying a cutoff of $P>0.99$ would yield only a small fraction of the transients actually in the data.}

\begin{deluxetable*}{lrrrcrrr}
\tablecaption{Classification of the DR3 dataset by the CNN and the transformer, using the median of the five folds and no probability threshold. \label{tab:dr3_summary}}
\tablehead{
\colhead{} & \multicolumn{3}{c}{CNN} & \colhead{} & \multicolumn{3}{c}{Transformer} \\
\cline{2-4} \cline{6-8}
\colhead{Class} & \colhead{Count} & \colhead{$P\geq0.9$ (\%)} & \colhead{Median $P$} &
\colhead{} & \colhead{Count} & \colhead{$P\geq0.9$ (\%)} & \colhead{Median $P$}
}
\startdata
GALAXY & 53,531,018 & 81.7 & 0.9778 & & 31,119,819 & 69.3 & 0.9664 \\
QSO    & 5,403,008  & 72.0 & 0.9974 & & 27,457,193 & 34.2 & 0.8707 \\
STAR   & 12,989,278 & 98.3 & 1.0000 & & 13,464,480 & 93.2 & 0.9909 \\
Ia     & 4,231      & 31.6 & 0.7125 & & 7,759      & 17.3 & 0.5730 \\
II     & 22,506     & 5.2  & 0.5297 & & 89,434     & 2.9  & 0.5068 \\
Ib/c   & 7,746      & 6.6  & 0.5393 & & 65,344     & 2.7  & 0.5515 \\
KN     & 31,388     & 2.9  & 0.5794 & & 14,494     & 6.8  & 0.5880 \\
TDE    & 14,547     & 6.2  & 0.5570 & & 14,145     & 1.3  & 0.4840 \\
\hline
Classified (total)         & 72,003,722 & 83.9 & 0.9925 & & 72,232,668 & 60.2 & 0.9327 \\
\enddata
\tablecomments{Each classified spectrum is assigned to its highest-probability class. Of the 72,232,668 \texttt{matterhorn} spectra, the CNN excluded 228,946 with non-finite flux and the transformer excluded none. The $P\geq0.9$ column is the percentage of the spectra assigned to that class whose winning probability is at least 0.9, and the median $P$ is the median winning probability of those spectra. The total row's median is that of the winning probability over all classified spectra, and its $P\geq0.9$ value is the count-weighted average of the class percentages, so it is rounded to the precision of the class values. Counts are raw assignments and are not corrected for contamination.}
\end{deluxetable*}

In order to efficiently verify the classifications, we first applied a series of selection-cuts to isolate the classifications with highest confidence. Since the transformer model has the higher overall accuracy, we selected candidates with a transformer-predicted class probability of at least $0.99$ (we used $0.9$ for TDEs, since they are more difficult to detect). We then used NGSF to fit the supernova and TDE classifications to existing templates. Kilonova candidates were excluded, as visual inspection of the ten highest-probability predictions yielded no viable detections. We then filtered these candidates further by requiring that the transformer classification matches the NGSF classification and also filtering down to those that have a supernova contribution of at least 35 percent. This yielded 462 SN Ia, 279 SN II, 100 SN Ib/c, and 24 TDE spectra of transient candidates. 

\begin{figure*}[t]
\centering
\includegraphics[width=0.7\columnwidth]{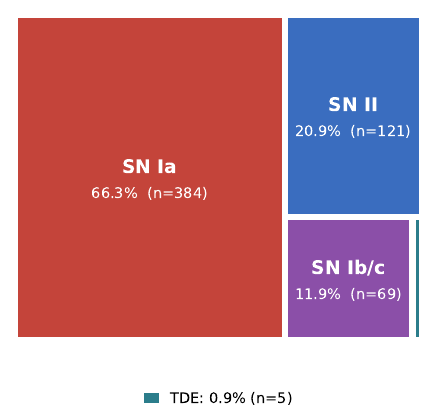}
\includegraphics[width=0.7\columnwidth]{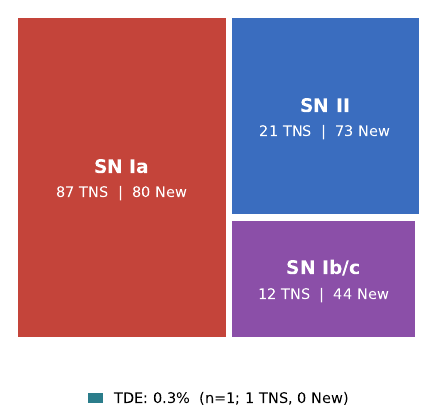}
\caption{Class distribution of all (left) and new (right) transients identified by the transformer-plus-NGSF pipeline in \texttt{matterhorn}. The area of each rectangle is proportional to the fraction of candidates in that class. Within each class, ``TNS'' indicates transients previously reported to TNS without a spectroscopic classification, while ``New'' indicates newly classified transients absent from TNS. None of the new transients were previously classified by \citet{hall_desi_2026}.}
\label{fig:treemap_new_dr3}
\end{figure*}

After performing visual inspection on these spectra, we found a total of 384 SN Ia, 121 SN II, 69 SN Ib/c, and 5 real TDEs (Figure \ref{fig:treemap_new_dr3}). Among these confirmed classifications lies a number of newly identified transients, which had no previous spectroscopic classification. These are also shown in Figure \ref{fig:treemap_new_dr3}. Performing this inspection also allowed us to quantify the precision and recall of the transformer-plus-NGSF method (Table~\ref{tab:transformer_metrics}).

\begin{table}
\centering
\caption{Per-class performance of the transformer-plus-NGSF classifier on the review sample of 555 unique transients found in \texttt{matterhorn}. Recall (true positive rate), precision, and false positive rate (FPR) are computed one-vs-rest.}
\label{tab:transformer_metrics}
\begin{tabular}{lrrrr}
\hline\hline
Class   & $N$ & Recall & Precision & FPR \\
\hline
SN~Ia   & 367 & 1.000  & 0.987     & 0.027 \\
SN~II   & 115 & 0.809  & 0.989     & 0.002 \\
SN~Ib/c &  68 & 0.912  & 0.886     & 0.016 \\
TDE     &   5 & 0.800  & 0.211     & 0.027 \\
\hline
\end{tabular}
\end{table}

\begin{figure}[ht]
\centering
\includegraphics[width=\columnwidth]{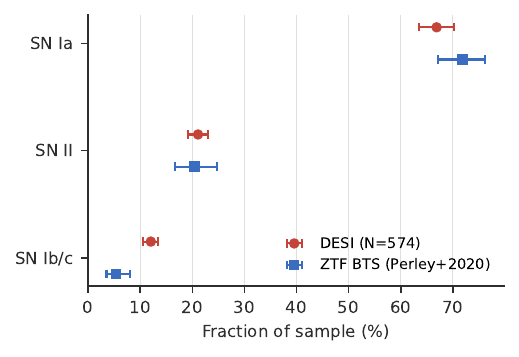}
\caption{Distribution of classifications compared to the ZTF Bright Transient Survey.}
\label{fig:class_fractions_desi_vs_bts}
\end{figure}

Figure~\ref{fig:class_fractions_desi_vs_bts} compares the class fractions of the confirmed supernovae in \texttt{matterhorn} with the relative supernova rates measured by the ZTF BTS \citep{fremling_zwicky_2020}. The DESI uncertainties are Poisson errors, $\sqrt{N_c}/N$, where $N_c$ is the number of confirmed objects in class $c$ and $N$ is the total. The BTS uncertainties are the errors reported by \citet{perley_zwicky_2020}. The fractions of SN~Ia ($66.9 \pm 3.4\%$ versus $71.9^{+4.3}_{-4.8}\%$) and SN~II ($21.1 \pm 1.9\%$ versus $20.4^{+4.3}_{-3.8}\%$) agree within $1\sigma$. DESI contains a higher fraction of SN~Ib/c ($12.0 \pm 1.4\%$ versus $5.3^{+2.7}_{-1.8}\%$). Differences in target selection between DESI, which observes transients serendipitously and through targeted follow-up, and the magnitude-limited BTS may contribute.

\begin{figure}[ht]
\centering
\includegraphics[width=\columnwidth]{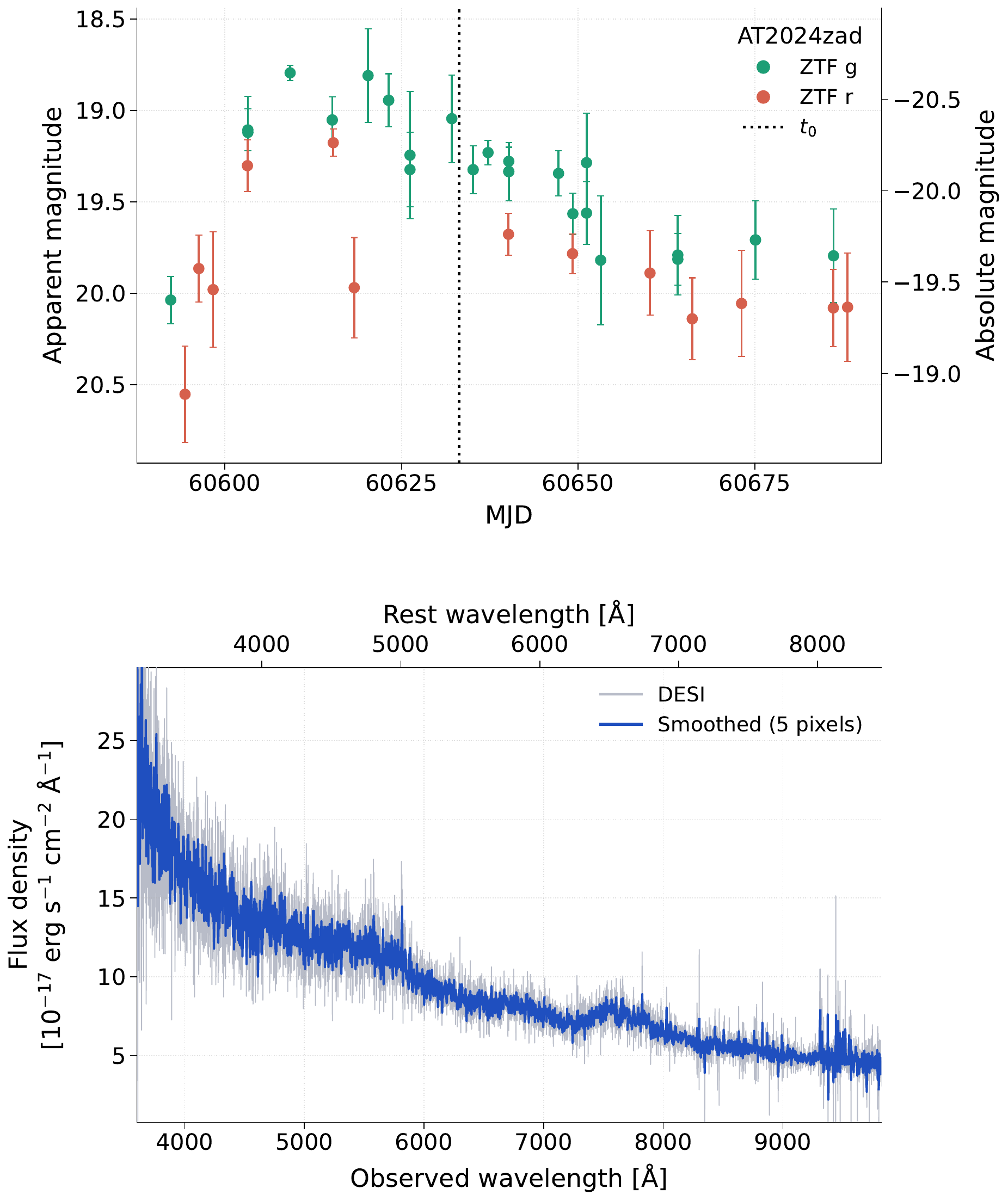}
\caption{ZTF light curve and DESI spectrum of the TDE discovered in DR3. The transformer correctly identified it with a probability of 96.60\%. The dotted vertical line on the light curve labeled $t_0$ marks the time the DESI spectrum was taken.}
\label{fig:AT2024zad_lightcurve_and_spectrum}
\end{figure}

The transformer found a particularly notable candidate in the DR3 dataset: target \texttt{39627438241612736}, a previously unclassified object that the transformer classified as a TDE with $96.6\%$ probability. Subsequent visual inspection of its spectrum and photometry (Figure~\ref{fig:AT2024zad_lightcurve_and_spectrum}) confirms this classification, highlighting the transformer's ability to discover rare transient phenomena within massive spectroscopic datasets.

On the other hand, the CNN classified this object as a quasar with 95.5\% probability, highlighting its susceptibility to misclassifying high-redshift sources. We discovered that this particular spectrum had been assigned an incorrect redshift of 1.635 by \verb|redrock|. However, the actual redshift obtained from NGSF is 0.161. After re-processing the spectrum with the corrected redshift and running it through the CNN, the model yielded the correct TDE classification with a 98.0\% probability. This reinforces the key limitation of fixed-grid neural networks: when applied to broad redshift distributions, objects whose key features fall outside the model's rest-frame input window are often misclassified, potentially causing rare transients such as TDEs to be overlooked.

Two additional spectra classified by the transformer as a Type Ia supernova and a galaxy failed to be processed by the CNN because \verb|redrock| assigned them erroneous redshifts of $z > 3$. The Type Ia supernova was on TNS but had not been previously classified. When shifted to the rest frame, these spectra were pushed entirely outside the CNN's fixed wavelength window. To remedy this, NGSF was run on both spectra to produce the correct redshifts of 0.035 for the galaxy and 0.094 for the SN Ia. {Although only two examples exhibited erroneous redshifts of this severity, other cases likely received inaccurate redshifts. These examples would cause some spectral features to be cut off, impacting the CNN's classification.} Without reliable redshift values, the CNN struggles to make accurate classifications.

Despite these challenges, the transformer yielded highly accurate predictions for spectra assigned high-confidence probabilities when combined with NGSF, as described in the next section. The primary exceptions were kilonovae, for which no positive examples exist in \texttt{matterhorn}, and TDEs, where only a single new candidate was identified. The spectra of the two highest-probability classifications for each class in \texttt{matterhorn} are presented in Appendix~\ref{sec:appendix_top_specs} for both models.

\subsection{Automated Classifications}

Given the increased interest in classifying significant numbers of SN Ia for their use as standard candles in cosmology, we attempt to determine if combining the results of the transformer with NGSF is capable of producing a sample that is pure enough to permit automated classification and reporting to TNS. We define the level of precision using known transients that were either reported to TNS or observed as part of the DESI spare fiber program, setting a threshold FPR $<0.5\%$, as in SNIascore \citep{fremling_sniascore_2021}. Here we define the FPR as the fraction of non-Ia spectra that are accepted as SN Ia. To perform this, we evaluate 1,018 spectra from the DESI Transients Survey for which NGSF fits are available. This sample contains 306 SN Ia spectra and 712 non-Ia spectra. 355 of these non-Ia spectra are host-dominated observations of reported transients. Given this sample size, $\text{FPR}=0.5\%$ corresponds to only 3--4 spectra, meaning that any measured FPR carries an uncertainty of roughly $\pm 0.3\%$.

Using the CNN alone, we achieve a recall of $74.8\pm 2.5\%$. With only the transformer model, we achieve a recall of $13.4\pm 2\%$. The disparate performance of the transformer is due to probability saturation on real spectra, where 17 non-Ia spectra have $P(\mathrm{Ia}) \geq 0.999$, alongside 187 of the 306 SN Ia. This exposes the issue that the transformer, and to a lesser extent the CNN, generally overestimates probabilities on host-dominated spectra. For such cases, we find that including the classification from NGSF can improve recall and reduce false positives. NGSF simultaneously fits the galaxy and transient spectra, and the resulting SN fraction provides the continuous statistic needed for a combined cut. If we require that the transformer classifies a spectrum as SN Ia with $P(\mathrm{Ia}) \geq 0.995$, that NGSF agrees that it is SN Ia, and that the NGSF SN fraction is $\geq 0.3$, we can significantly improve the recall to $85.9\pm 2\%$ with $0.4\pm 0.3\%$ FPR. Combining these two tools, we are able to achieve near parity with SNIascore, which boasts ${\sim}90\%$ recall at $0.5\%$ FPR on its validation set and $83\%$ on its test set \citep{fremling_sniascore_2021}. {Ultimately, this is a result of the fact that model class probabilities are specific to each architecture and do not correspond directly to calibrated statistical probabilities. Achieving a false positive rate matching a given probability threshold requires tuning a separate cut for each model and class. Consequently, class probabilities cannot be compared directly between the CNN and the transformer, and classification cuts must be tailored to each model individually.}

While SN Ia cosmology requires even more complete datasets, being able to reject known non-Ia spectra to reduce the amount of human intervention required is quite valuable. Here, rejecting any spectrum with $P(\mathrm{Ia}) < 0.5$ whose NGSF best fit is not a SN Ia removes $56\%$ of the sample while losing only 5 SN Ia ($1.6\%$). This would effectively halve the manual inspection required to produce a pure and complete dataset.

It is also informative to examine precision operating characteristics across different classifiers at fixed recall thresholds. Appendix~\ref{sec:precision} provides detailed breakdowns in Tables~\ref{tab:cnn_precision_at_recall} and \ref{tab:transformer_precision_at_recall} for both the CNN and transformer models across a range of recall targets.

Evaluating metrics at fixed threshold operating points follows the comparison framework established by \citet{Lochner_2016} on the Supernova Photometric Classification Challenge (SPCC) dataset. For instance, requiring a high-completeness $90\%$ recall ($R \ge 0.90$) threshold for Type~Ia supernovae yielded purities of $87\%$, $77\%$, $75\%$, and $87\%$ across their evaluated feature-extraction methods (SALT2, Model~1, Model~2, and wavelets, respectively).

Applying this same high-completeness constraint ($R \ge 0.90$) on the validation set, our CNN and transformer models achieve Type~Ia purities of $80.0\%$ and $89.1\%$, respectively. When we group all transient classes into a single category (SN~Ia, SN~II, SN~Ib/c, KN, and TDE) and all ``non-transient'' classes (including quasars) into another (QSO, GALAXY, and STAR) while requiring $R \ge 0.90$, the CNN reaches $84.3\%$ precision and the transformer achieves $89.3\%$. This demonstrates strong precision retention even under high completeness constraints.

\section{Conclusion}
\label{sec:conclusion}

The performance of both the CNN and transformer architectures on spectroscopic classification showcases the efficiency they could add to current transient identification pipelines. As DESI’s spare fiber program and other wide-area spectroscopic surveys continue to expand, automated systems are essential to keep pace with the increasing data volume. Within the redshift ranges tested here ($0<z<3$), the tokenized transformer achieves higher accuracy than the CNN, and higher recall and F1 for every transient class. Its redshift-invariant framework provides a distinct advantage in cases where DESI's redshift-fitting pipeline, \verb|redrock|, yields inaccurate fits. 

While both classification methods yield promising results, both models are constrained by the domain gap between injected training data and real observational spectra. Our findings in Section~\ref{sec:training}, showing that the models perform much worse on subtypes with no representative template, indicate that our training set lacks diversity relative to real data, which spans a wider range of spectral shapes within a class. In addition, injecting noise based on randomly sampled effective exposure times improved recall on real data, suggesting that more accurate noise modeling could yield further gains. Future iterations of this work could incorporate augmented real ToO spectra into the training set to reduce this disparity. This would allow us to grow our training dataset while retaining the features of real data that simulations struggle to reproduce. Additionally, as wider surveys continue to accumulate spectra of rare transient classes, incorporating these real samples directly into the training pipeline will further bridge the domain gap.

Applying the classifiers to DESI's DR3 dataset yielded a diverse sample of newly discovered transients, including rare phenomena such as TDEs. While the CNN misclassified DESI candidate \verb|39627438241612736| as a quasar, the transformer correctly identified it as a previously unclassified TDE spectrum. This highlights the use of automated classification for transient discovery without human intervention. Furthermore, it demonstrates the advantage of redshift-invariant architectures, which can recover distinctive transient features that fixed-grid neural network classifiers miss.

We propose that the optimal balance between efficiency and accuracy is achieved through a multi-tiered pipeline: the automated classifier first identifies initial transient candidates, \texttt{NGSF} then verifies those classifications, and manual vetting is reserved for final confirmation and anomaly detection. This approach significantly reduces the volume of spectra requiring visual inspection. Since Type Ia supernovae constitute the vast majority of observed transients, the high recall rates achieved by the transformer (96\%) suggest that the primary transient population will be reliably recovered.

Additionally, as attention-based machine learning architectures continue to evolve, automated spectroscopic classifiers will achieve even higher accuracy. Our findings demonstrate that applying a redshift-invariant tokenized transformer to spectroscopic transient classification offers a distinct advantage over traditional neural networks anchored to a fixed wavelength grid. This performance suggests that future spectroscopic modeling may increasingly favor redshift-invariant frameworks over fixed-grid implementations. Furthermore, self-attention mechanisms remain relatively unexplored in astronomical spectral classification. Our results highlight their potential, as self-attention may contribute as significantly to model performance as redshift invariance itself.

{With DESI Run 2 scheduled to start around 2029 \citep{schlegel2022spectroscopicroadmapcosmic} and the Spectroscopic Stage 5 Experiment \citep[Spec-S5;][]{besuner_spectroscopic_2025} being planned, our automated transient classification pipeline will continue to be useful as these surveys amass millions of new spectra over their lifetimes. Finally, we intend for these methods to be extended beyond DESI observations to other upcoming spectroscopic surveys, such as the 4-metre Multi-Object Spectroscopic Telescope \citep[4MOST;][]{de_Jong_2012}.}

\section{Data Availability}
The data underlying the figures and the trained CNN and transformer models are available on Zenodo \citep{yu_2026_24619815}.

\begin{acknowledgments}

AP is supported by NSF Grant No. 2308193. We thank Barnabas Poczos for useful discussion.

This material is based upon work supported by the U.S. Department of Energy (DOE), Office of Science, Office of High-Energy Physics, under Contract No. DE–AC02–05CH11231, and by the National Energy Research Scientific Computing Center, a DOE Office of Science User Facility under the same contract. Additional support for DESI was provided by the U.S. National Science Foundation (NSF), Division of Astronomical Sciences under Contract No. AST-0950945 to the NSF’s National Optical-Infrared Astronomy Research Laboratory; the Science and Technology Facilities Council of the United Kingdom; the Gordon and Betty Moore Foundation; the Heising-Simons Foundation; the French Alternative Energies and Atomic Energy Commission (CEA); the Secretariat of Science, Humanities, Technology and Innovation (SECIHTI) of Mexico; the Ministry of Science, Innovation and Universities of Spain (MICIU/AEI/10.13039/501100011033), and by the DESI Member Institutions: \url{https://www.desi.lbl.gov/collaborating-institutions}.

The DESI Legacy Imaging Surveys consist of three individual and complementary projects: the Dark Energy Camera Legacy Survey (DECaLS), the Beijing-Arizona Sky Survey (BASS), and the Mayall z-band Legacy Survey (MzLS). DECaLS, BASS and MzLS together include data obtained, respectively, at the Blanco telescope, Cerro Tololo Inter-American Observatory, NSF’s NOIRLab; the Bok telescope, Steward Observatory, University of Arizona; and the Mayall telescope, Kitt Peak National Observatory, NOIRLab. NOIRLab is operated by the Association of Universities for Research in Astronomy (AURA) under a cooperative agreement with the National Science Foundation. Pipeline processing and analyses of the data were supported by NOIRLab and the Lawrence Berkeley National Laboratory. Legacy Surveys also uses data products from the Near-Earth Object Wide-field Infrared Survey Explorer (NEOWISE), a project of the Jet Propulsion Laboratory/California Institute of Technology, funded by the National Aeronautics and Space Administration. Legacy Surveys was supported by: the Director, Office of Science, Office of High Energy Physics of the U.S. Department of Energy; the National Energy Research Scientific Computing Center, a DOE Office of Science User Facility; the U.S. National Science Foundation, Division of Astronomical Sciences; the National Astronomical Observatories of China, the Chinese Academy of Sciences and the Chinese National Natural Science Foundation. LBNL is managed by the Regents of the University of California under contract to the U.S. Department of Energy. The complete acknowledgments can be found at \url{https://www.legacysurvey.org/}.

Any opinions, findings, and conclusions or recommendations expressed in this material are those of the author(s) and do not necessarily reflect the views of the U. S. National Science Foundation, the U. S. Department of Energy, or any of the listed funding agencies. 

The authors are honored to be permitted to conduct scientific research on I'oligam Du'ag (Kitt Peak), a mountain with particular significance to the Tohono O’odham Nation.

We used Claude (Anthropic; Fable 5.1, Opus 5.5 and Sonnet 5), a large language model, as a coding and writing assistant. It was used to write and debug Python code for data preparation, model training (including the five-fold cross-validation setup and the cluster job scripts), evaluation, and figure generation, to help diagnose bugs in the analysis pipeline, and to help with \LaTeX\ figure and table layout. The authors ran all generated code, checked its outputs, edited the text it drafted, and take full responsibility for the analysis, the scientific claims, and all citations.
\end{acknowledgments}

\facilities{KPNO:Mayall}

\software{astropy \citep{2013A&A...558A..33A,2018AJ....156..123A,2022ApJ...935..167A}, Numpy \citep{harris2020array}, Redrock \citep{Redrock.Bailey.2024}, Superfit \citep{howell_gemini_2005}, NGSF \citep{goldwasser_next_2022}, TensorFlow/Keras \citep{tensorflow2015-whitepaper}, scikit-learn \citep{scikit-learn}, Matplotlib \citep{Hunter:2007}, h5py \citep{andrew_collette_2021_4584676}, pandas \citep{reback2020pandas, mckinney-proc-scipy-2010}
          }

\clearpage
\bibliography{sample701}{}
\bibliographystyle{aasjournalv7}
\clearpage

\clearpage

\appendix
\onecolumngrid
In this appendix, we present the fiber origin of the validation spectra (Appendix~\ref{sec:appendix_fiber}), example spectra and redshift distributions of the training and validation sets for each class (Appendix~\ref{sec:appendix_spectra}), the architectures of the CNN and transformer (Appendix~\ref{sec:appendix_architecture}), the per-class classification metrics of both models on simulated and real validation data (Appendix~\ref{sec:appendix_metrics}), the top classification samples of both models in \texttt{matterhorn} (Appendix~\ref{sec:appendix_top_specs}), and the precision of both models at fixed recall (Appendix~\ref{sec:precision}).
\vspace{0.5in}

\tabletypesize{\small}
\renewcommand{\arraystretch}{1.25}

\section{Fiber Origin of the Spectra}
\label{sec:appendix_fiber}

\startlongtable
\begin{deluxetable}{lrcc}
\tablecaption{Fiber origin of the validation spectra, by true class. \label{tab:fiber_validation}}
\tablehead{
\colhead{Class} & \colhead{$N$} & \colhead{ToO fiber, $N$ (\%)} & \colhead{Survey-catalog match, $N$ (\%)}
}
\startdata
GALAXY  & 478   & 423 (88.5\%)   & 55 (11.5\%)  \\
QSO     & 200   & 197 (98.5\%)   & 3 (1.5\%)    \\
STAR    & 53    & 49 (92.5\%)    & 4 (7.5\%)    \\
SN Ia   & 627   & 390 (62.2\%)   & 237 (37.8\%) \\
SN II   & 131   & 91 (69.5\%)    & 40 (30.5\%)  \\
SN Ib/c & 66    & 53 (80.3\%)    & 13 (19.7\%)  \\
TDE     & 8     & 1 (12.5\%)     & 7 (87.5\%)   \\
\hline
All     & 1,563 & 1,204 (77.0\%) & 359 (23.0\%) \\
\enddata
\end{deluxetable}

Table~\ref{tab:fiber_validation} categorizes the spectra by fiber origin. Target of Opportunity (ToO) spectra were observed via DESI's spare fiber program~\citep{hall_desi_2026}, whereas survey-catalog matches represent DESI spectra crossmatched with external catalogs, such as the Transient Name Server (TNS). In DESI's third data release, ToO and survey-catalog matches collectively comprise only 0.004\% of the total dataset.

\clearpage
\section{Training and Validation Spectra}
\label{sec:appendix_spectra}

\begin{figure}[!ht]
\centering
\includegraphics[width=\textwidth,height=0.8\textheight,keepaspectratio]{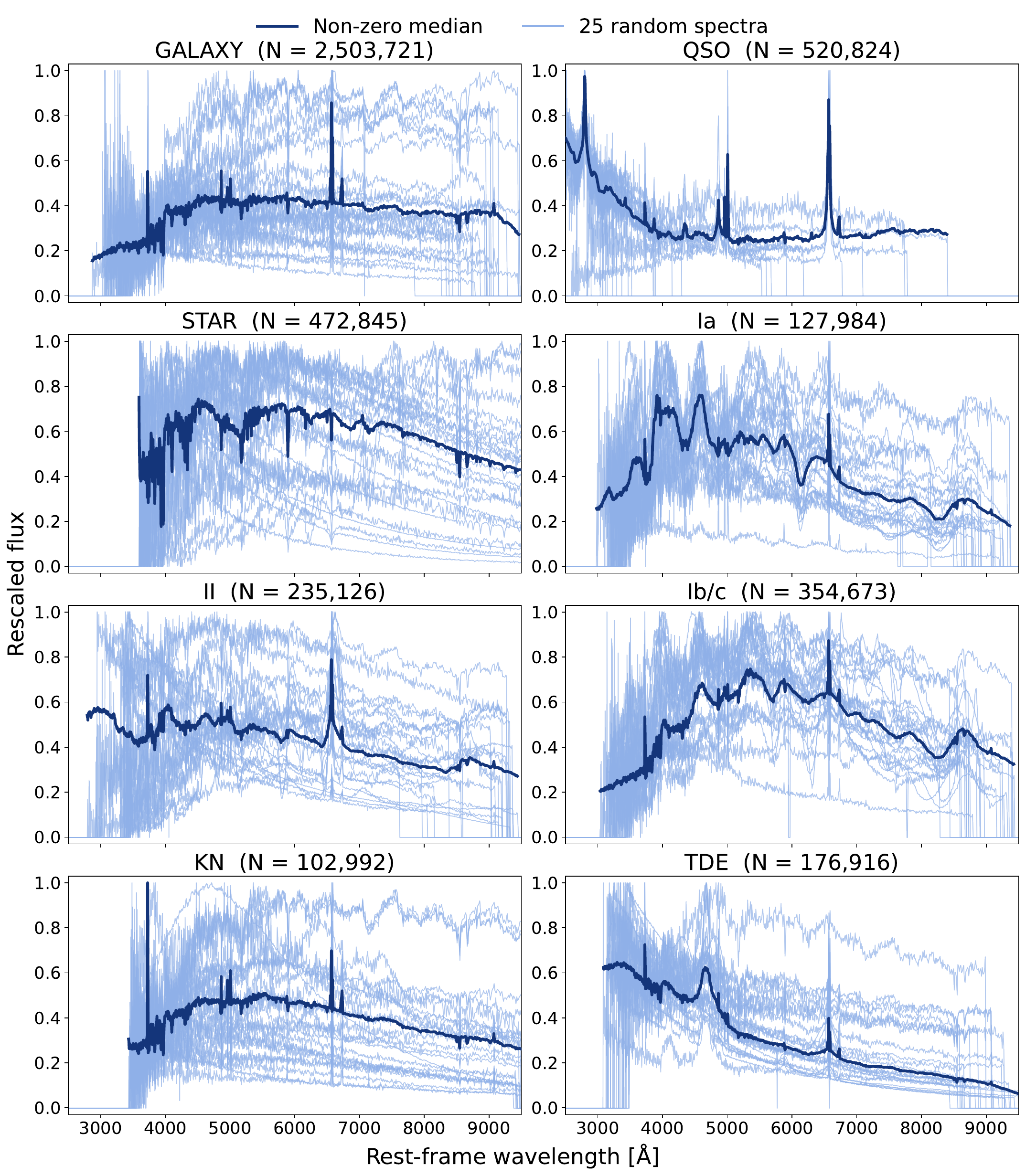}
\caption{Simulated training spectra for each class, shown as input to the convolutional neural network: shifted to the rest frame and scaled to the range 0--1. In each panel the dark blue line is the median spectrum of the class, taken over all $N$ spectra, and the light blue lines are 25 randomly chosen individual spectra.}
\label{fig:training_spectra_by_class}
\end{figure}

\clearpage

\begin{figure}[p]
\centering
\includegraphics[width=\textwidth,height=0.88\textheight,keepaspectratio]{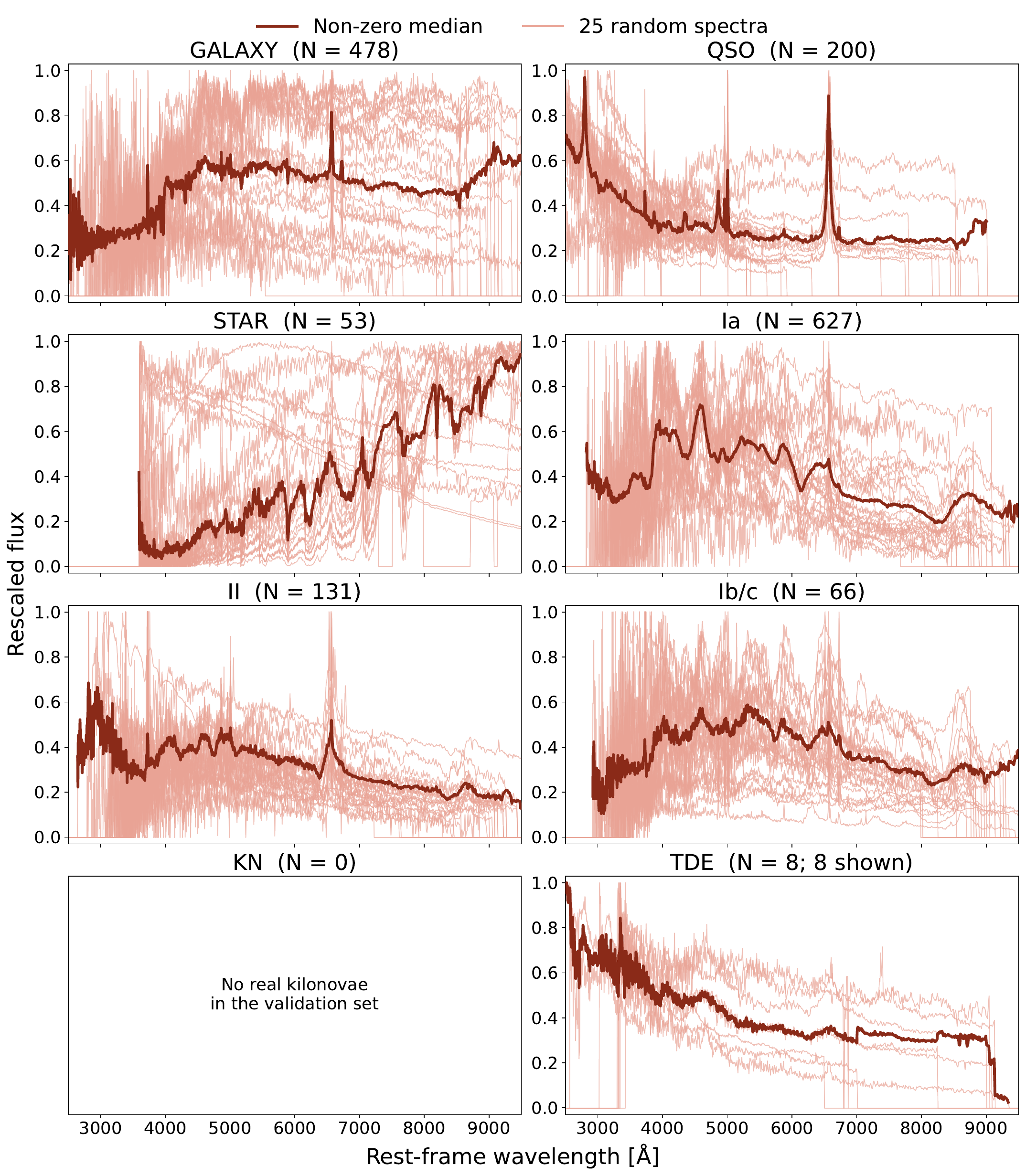}
\caption{Same as Figure~\ref{fig:training_spectra_by_class} for the real DESI validation set, with the median spectrum in dark red and 25 randomly chosen individual spectra in light red. Only 8 TDE spectra are in the validation set, so all 8 are shown. There are no real kilonovae to validate on.}
\label{fig:validation_spectra_per_class}
\end{figure}

\clearpage
\begin{deluxetable*}{llrrrr}
\tablecaption{Redshift distribution of each class in the training and validation sets. \label{tab:redshift_ranges}}
\tablehead{
\colhead{Class} & \colhead{Set} & \colhead{$N$} & \colhead{Min} & \colhead{Median} & \colhead{Max}
}
\startdata
\multirow{2}{*}{GALAXY}
  & Training   & 2,503,721 & $-$0.0019 & 0.1084 & 1.6972 \\
  & Validation &       478 & $-$0.0013 & 0.1358 & 1.6945 \\[4pt]
\multirow{2}{*}{QSO}
  & Training   &   520,824 &     0.0513 & 1.3177 & 2.9324 \\
  & Validation &       200 &     0.0234 & 0.3800 & 2.2232 \\[4pt]
\multirow{2}{*}{STAR}
  & Training   &   472,845 & $-$0.0020 & $-$0.0000 & 0.0020 \\
  & Validation &        53 & $-$0.0013 & $-$0.0000 & 0.0014 \\[4pt]
\multirow{2}{*}{SN Ia}
  & Training   &   127,984 &     0.0150 & 0.1062 & 0.4935 \\
  & Validation &       627 & $-$0.0016 & 0.1200 & 1.5370 \\[4pt]
\multirow{2}{*}{SN II}
  & Training   &   235,126 &     0.0151 & 0.0929 & 0.4998 \\
  & Validation &       131 &     0.0050 & 0.0700 & 0.9850 \\[4pt]
\multirow{2}{*}{SN Ib/c}
  & Training   &   354,673 &     0.0150 & 0.0973 & 0.4985 \\
  & Validation &        66 &     0.0050 & 0.0875 & 1.4158 \\[4pt]
\multirow{2}{*}{KN}
  & Training   &   102,992 &     0.0000 & 0.0314 & 0.0500 \\
  & Validation &         0 & \nodata    & \nodata & \nodata \\[4pt]
\multirow{2}{*}{TDE}
  & Training   &   176,916 &     0.0150 & 0.1003 & 0.3000 \\
  & Validation &         8 &     0.0500 & 0.0875 & 0.5100 \\
\enddata
\tablecomments{Redshifts are from the simulation for the training set. For the validation set, $z$ is the redshift used to shift each spectrum to the rest frame: the Redrock redshift for galaxies, QSOs and stars, the NGSF redshift for transients where available, and two corrected values for the spectra described in Section \ref{sec:classifications}. The small negative redshifts arise from measurement noise around $z = 0$. The validation set contains no real kilonovae.}
\end{deluxetable*}
\onecolumngrid 
\clearpage

\section{Model Architectures}
\label{sec:appendix_architecture}

\begingroup
\renewcommand{\arraystretch}{1}
\begin{table*}[!ht]
    \centering
    \small
    \begin{tabular}{llcc}
        \toprule
        Layer / Block & Details / Configuration & Output Shape & Parameters \\
        \midrule
        Input & 1D Spectrum Bins & $(1024, 1)$ & 0 \\
        \midrule
        \textbf{Conv Block 1} & Conv1D ($K=8$, $L=5$), BatchNorm, ReLU & $(1024, 8)$ & 80 \\
                              & MaxPool1D (Pool Size $= 2$) & $(512, 8)$ & 0 \\
        \midrule
        \textbf{Conv Block 2} & Conv1D ($K=16$, $L=5$), BatchNorm, ReLU & $(512, 16)$ & 720 \\
                              & MaxPool1D (Pool Size $= 2$) & $(256, 16)$ & 0 \\
        \midrule
        \textbf{Conv Block 3} & Conv1D ($K=32$, $L=5$), BatchNorm, ReLU & $(256, 32)$ & 2,720 \\
                              & MaxPool1D (Pool Size $= 2$) & $(128, 32)$ & 0 \\
        \midrule
        \textbf{Conv Block 4} & Conv1D ($K=64$, $L=5$), BatchNorm, ReLU & $(128, 64)$ & 10,560 \\
                              & MaxPool1D (Pool Size $= 2$) & $(64, 64)$ & 0 \\
        \midrule
        Flatten & Vectorization & $(4096,)$ & 0 \\
        Dense & Fully Connected ($256$ units), ReLU + Dropout (0.4) & $(256,)$ & 1,048,832 \\
        Output & Fully Connected (Softmax, 8 classes) & $(8,)$ & 2,056 \\
        \midrule
        \textbf{Total} & \textbf{Trainable: 1,064,728 | Non-trainable: 240} & & \textbf{1,064,968} \\
        \bottomrule
    \end{tabular}
    \caption{Architecture summary of the 1D Convolutional Neural Network used for spectral classification across 8 output categories. Here $K$ denotes the number of feature filters and $L$ represents the kernel length. The 240 non-trainable parameters come from the BatchNorm layers of the CNN, where a running mean and variance are updated during training and not learned through backpropagation.
}
    \label{tab:snnet_architecture}
\end{table*}

\begin{table*}[!ht]
    \centering
    \small
    \begin{tabular}{llcc}
        \toprule
        Layer / Block & Details / Configuration & Output Shape & Parameters \\
        \midrule
        Input & Flux, S/N and mask channels on 1024 $\ln\lambda$ bins & $(3, 1024)$ & 0 \\
        \midrule
        \textbf{Patch embedding} & Conv1D ($K=384$, $L=16$, stride 8) & $(127, 384)$ & 18,816 \\
        \midrule
        \textbf{Encoder block} ($\times 8$) & LayerNorm, multi-head self-attention (6 heads, RoPE), residual & $(127, 384)$ & 590,976 \\
            & LayerNorm, MLP ($384 \rightarrow 1536 \rightarrow 384$, GELU, dropout 0.1), residual & $(127, 384)$ & 1,182,336 \\
            & \textit{Per block} & & \textit{1,773,312} \\
        \midrule
        Final LayerNorm & & $(127, 384)$ & 768 \\
        Pooling & Mean over valid tokens & $(384,)$ & 0 \\
        Output & LayerNorm, fully connected (softmax, 8 classes) & $(8,)$ & 3,848 \\
        \midrule
        \textbf{Total} & \textbf{Trainable: 14,209,928 | Non-trainable: 0} & & \textbf{14,209,928} \\
        \bottomrule
    \end{tabular}
    \caption{Architecture of the transformer model used for transient classification.}
    \label{tab:transformer_architecture}
\end{table*}
\endgroup

\clearpage

\section{Classification Performance Metrics}
\label{sec:appendix_metrics}

\startlongtable
\begin{deluxetable*}{l rccc c rccc}
\tablecaption{Classification Performance Metrics for the Transformer and CNN Models on Simulated Training Data}
\label{tab:performance_metrics_simulated}
\tablehead{
\colhead{} & \multicolumn{4}{c}{Transformer} & \colhead{} & \multicolumn{4}{c}{CNN} \\
\cline{2-5} \cline{7-10}
\colhead{Class} & \colhead{Support ($n$)} & \colhead{Precision} & \colhead{Recall} & \colhead{F1-score} & \colhead{} & \colhead{Support ($n$)} & \colhead{Precision} & \colhead{Recall} & \colhead{F1-score}
}
\startdata
GALAXY           & 2,503,721 & 0.99 & 0.96 & 0.98 & & 2,503,721 & 0.97 & 0.96 & 0.97 \\
QSO              &   548,016 & 0.98 & 1.00 & 0.99 & &   520,824 & 0.97 & 0.99 & 0.98 \\
STAR             &   472,845 & 1.00 & 1.00 & 1.00 & &   472,845 & 1.00 & 1.00 & 1.00 \\
SN Ia            &   127,984 & 0.95 & 1.00 & 0.97 & &   127,984 & 0.93 & 0.99 & 0.96 \\
SN II            &   235,126 & 0.91 & 0.97 & 0.94 & &   235,126 & 0.92 & 0.87 & 0.89 \\
SN Ib/c          &   354,673 & 0.93 & 0.98 & 0.96 & &   354,673 & 0.95 & 0.92 & 0.93 \\
KN               &   102,992 & 0.81 & 0.93 & 0.87 & &   102,992 & 0.67 & 0.84 & 0.74 \\
TDE              &   176,916 & 0.95 & 0.98 & 0.96 & &   176,916 & 0.89 & 0.97 & 0.93 \\
\hline
Accuracy         & 4,522,273 & \multicolumn{3}{c}{0.97} & & 4,495,081 & \multicolumn{3}{c}{0.96} \\
Macro Avg        & 4,522,273 & 0.94 & 0.98 & 0.96 & & 4,495,081 & 0.91 & 0.94 & 0.92 \\
Weighted Avg     & 4,522,273 & 0.98 & 0.97 & 0.97 & & 4,495,081 & 0.96 & 0.96 & 0.96 \\
\enddata
\tablecomments{Metrics evaluated on simulated spectra held out during cross-validation, pooled across all five folds. Each spectrum is scored by the one fold model that did not train on it. The training pools differ only in their quasars: the CNN's excludes the 27,192 quasars at $z > 2.93$, whose spectra fall entirely blueward of its rest-frame window (2500--9500~\AA). STAR metrics round to 1.00 for both models.}
\end{deluxetable*}
\onecolumngrid

\startlongtable
\begin{deluxetable*}{l c ccc c ccc}
\tablecaption{Classification Performance Metrics for the Transformer and CNN Models on Real Validation Data}
\label{tab:performance_metrics}
\tablehead{
\colhead{} & \colhead{} & \multicolumn{3}{c}{Transformer} & \colhead{} & \multicolumn{3}{c}{CNN} \\
\cline{3-5} \cline{7-9}
\colhead{Class} & \colhead{Support ($n$)} & \colhead{Precision} & \colhead{Recall} & \colhead{F1-score} & \colhead{} & \colhead{Precision} & \colhead{Recall} & \colhead{F1-score}
}
\startdata
GALAXY           & 478  & 0.94 & 0.55 & 0.70 & & 0.86 & 0.53 & 0.65 \\
QSO              & 200  & 0.74 & 0.90 & 0.81 & & 0.76 & 0.94 & 0.84 \\
STAR             & 53   & 0.75 & 0.81 & 0.78 & & 0.75 & 0.98 & 0.85 \\
SN Ia            & 627  & 0.85 & 0.96 & 0.90 & & 0.82 & 0.89 & 0.85 \\
SN II            & 131  & 0.64 & 0.90 & 0.75 & & 0.66 & 0.82 & 0.73 \\
SN Ib/c          & 66   & 0.54 & 0.59 & 0.57 & & 0.54 & 0.56 & 0.55 \\
KN               & 0    & \nodata & \nodata & \nodata & & \nodata & \nodata & \nodata \\
TDE              & 8    & 0.38 & 0.62 & 0.48 & & 0.16 & 0.50 & 0.24 \\
\hline
Accuracy         & 1563 & \multicolumn{3}{c}{0.80} & & \multicolumn{3}{c}{0.76} \\
Macro Avg        & 1563 & 0.61 & 0.67 & 0.62 & & 0.57 & 0.65 & 0.59 \\
Weighted Avg     & 1563 & 0.83 & 0.80 & 0.79 & & 0.79 & 0.76 & 0.76 \\
\enddata
\tablecomments{Metrics evaluated on the DTS validation set ($n=1563$), using the per-class median of the five fold models' probabilities. Kilonovae (KN) scores are reported as missing (\nodata) due to zero positive ground-truth spectra in the validation set; the macro averages include KN as zero.}
\end{deluxetable*}
\onecolumngrid

\section{Top Classification Spectroscopic Samples}
\label{sec:appendix_top_specs}

\begin{figure}[!ht]
\centering
\includegraphics[width=\textwidth,height=0.82\textheight,keepaspectratio]{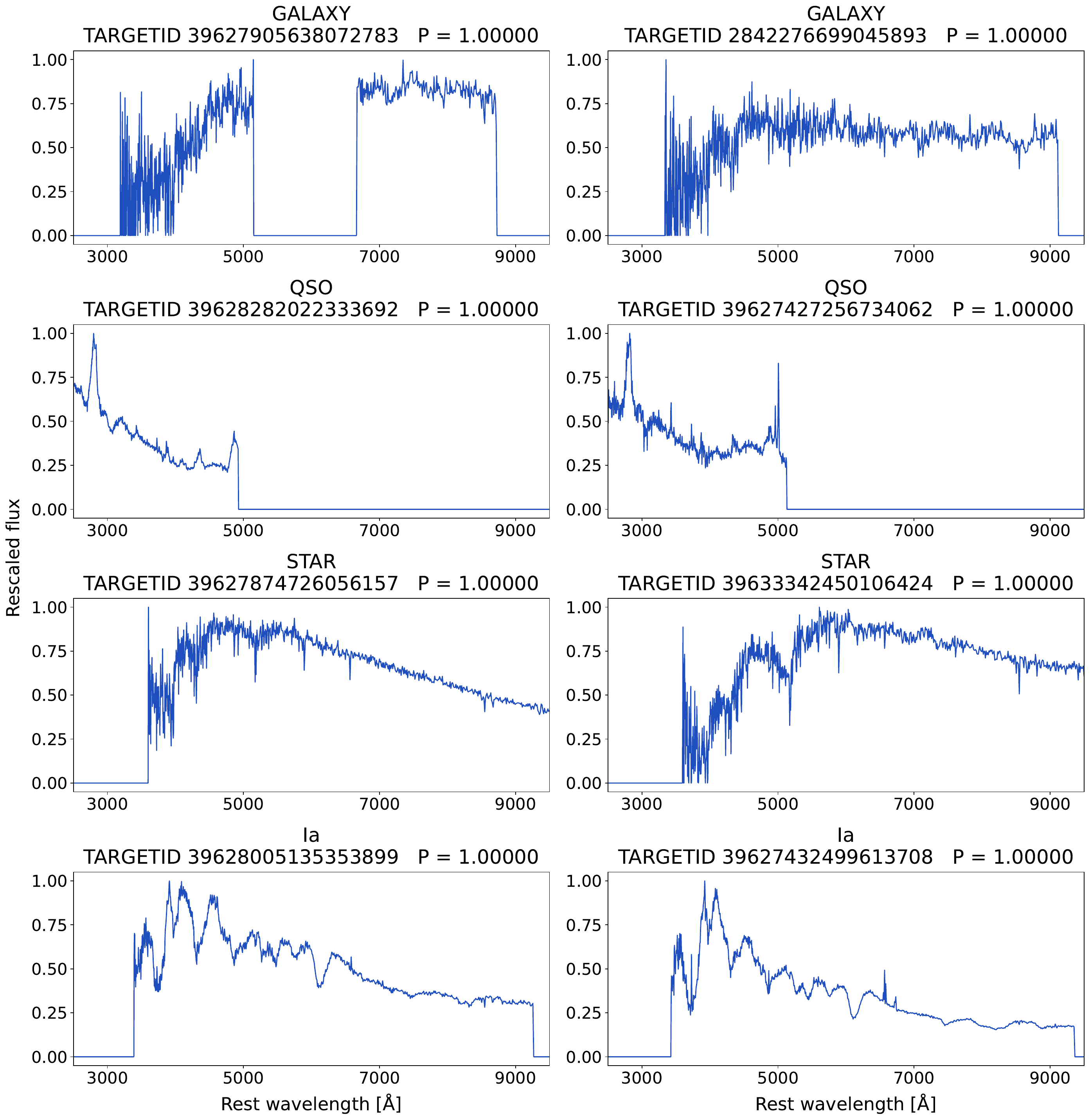}
\caption{The two highest-confidence CNN classifications in \texttt{matterhorn} for each of the GALAXY, quasar (QSO), STAR, and SN~Ia classes (one class per row). Each panel is titled with the class, the DESI \texttt{TARGETID}, and the CNN class probability $P$ (median over the five folds). Spectra are shown in the rest frame and scaled to the range 0--1, as input to the network.}
\label{fig:cnn_top2_a}
\end{figure}

\clearpage

\begin{figure}[p]
\centering
\includegraphics[width=\textwidth]{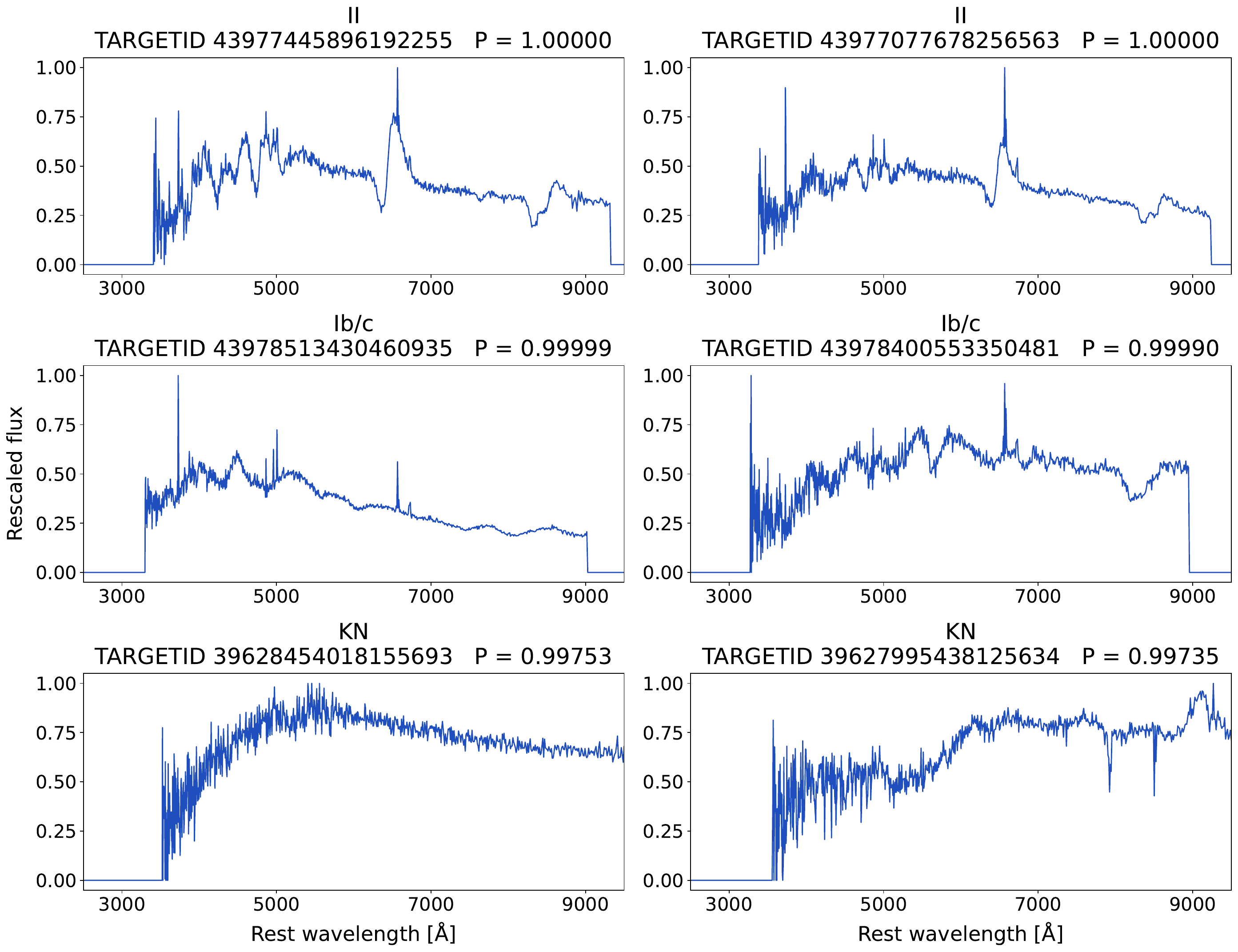}
\caption{Same as Figure~\ref{fig:cnn_top2_a}, for the SN~II, SN~Ib/c, and KN classes. The spectra classified as KN contain no features strong enough to confirm the classification. No TDEs are shown: on inspection, the highest-confidence TDE candidates appear to be stars to which an inaccurate Redrock redshift was applied.}
\label{fig:cnn_top2_b}
\end{figure}

\clearpage

\begin{figure}[!ht]
\centering
\includegraphics[width=\textwidth,height=0.82\textheight,keepaspectratio]{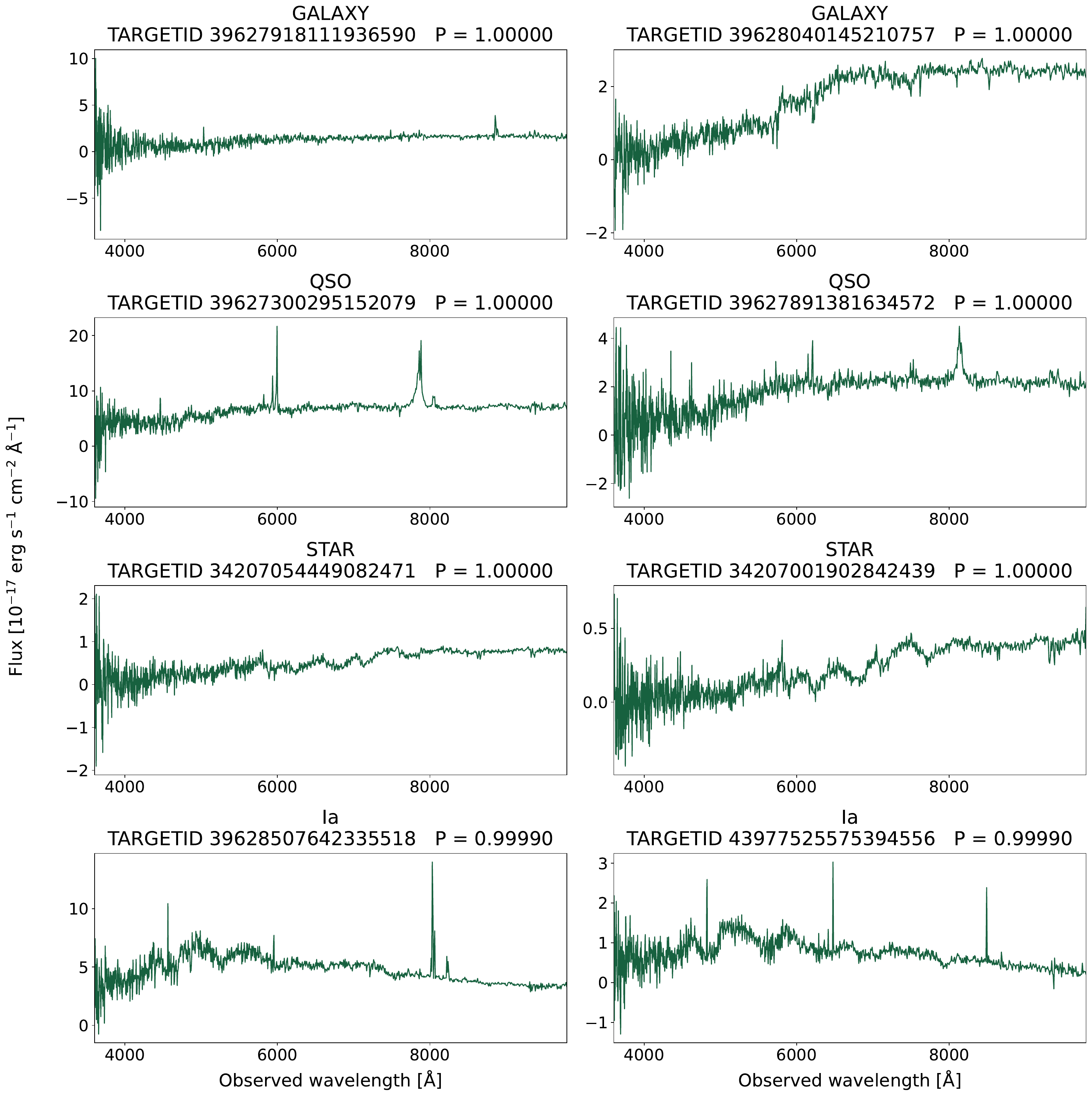}
\caption{The two highest-confidence transformer classifications in \texttt{matterhorn} for each of the GALAXY, QSO, STAR, and SN~Ia classes (one class per row). Each panel is titled with the class, the DESI \texttt{TARGETID}, and the transformer class probability $P$ (median over the five folds).}
\label{fig:trans_top2_a}
\end{figure}

\clearpage

\begin{figure*}
\centering
\includegraphics[width=\textwidth]{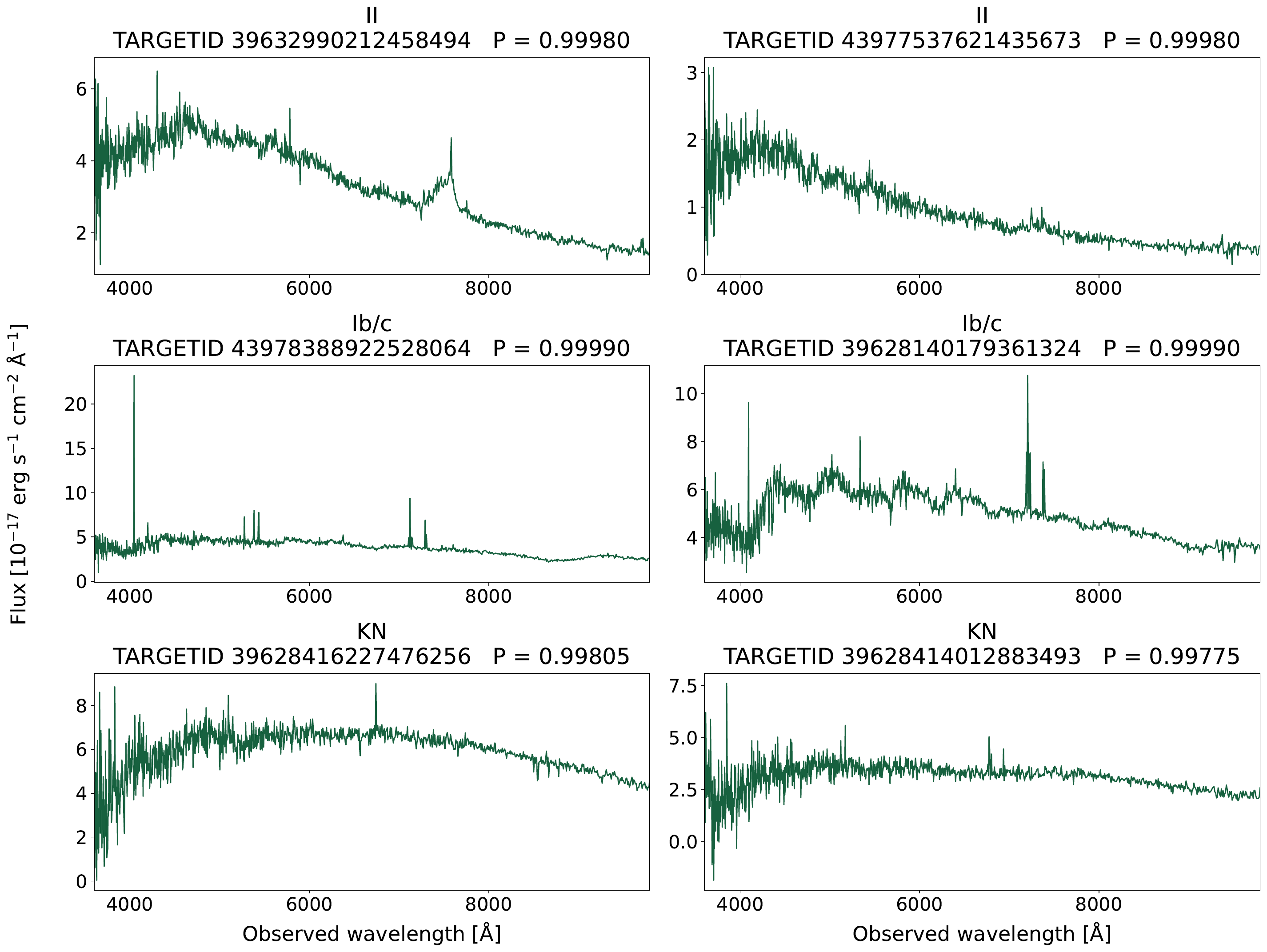}
\caption{Same as Figure~\ref{fig:trans_top2_a}, for the SN~II, SN~Ib/c, and KN classes. As in Figure~\ref{fig:cnn_top2_b}, the spectra classified as KN do not show features strong enough to confirm the classification, and the highest-confidence TDE candidates are not shown because they appear to be other types of object. Visual inspection of lower-ranked candidates may still find objects of interest, such as the one in Figure~\ref{fig:AT2024zad_lightcurve_and_spectrum}.}
\label{fig:trans_top2_b}
\end{figure*}

\clearpage

\section{Precision at Fixed Recall}
\label{sec:precision}

Tables~\ref{tab:cnn_precision_at_recall} and~\ref{tab:transformer_precision_at_recall} give the precision of each model on the validation set at fixed recall. For each class, spectra are ranked by the five-fold median probability of that class, and the precision is measured at the highest probability threshold for which the recall is at least $R$. This is a one-vs-rest threshold, not the highest-probability class. For the transient (excluding quasars) versus non-transient row, the score is the summed probability of the transient classes (SN Ia, SN II, SN Ib/c, KN and TDE). $N$ is the number of validation spectra of each class. With only eight TDE spectra, recall changes in steps of 1/8, so the TDE values at $R \geq 0.95$ and $R \geq 0.90$ (and at $R \geq 0.85$ and $R \geq 0.80$) are identical and poorly determined. Precision also depends on the class mix of the validation set and does not carry over directly to \texttt{matterhorn}.

\begingroup
\renewcommand{\arraystretch}{1.15}
\startlongtable
\begin{deluxetable}{lccccc}
\tablecaption{CNN precision at fixed recall on the validation set. \label{tab:cnn_precision_at_recall}}
\tablehead{
\colhead{Class} & \colhead{$N$} & \colhead{$R \geq 0.95$} & \colhead{$R \geq 0.90$} & \colhead{$R \geq 0.85$} & \colhead{$R \geq 0.80$}
}
\startdata
GALAXY  & 478 & 0.493 & 0.589 & 0.685 & 0.732 \\
QSO     & 200 & 0.514 & 0.826 & 0.859 & 0.889 \\
STAR    & 53  & 0.750 & 0.774 & 0.767 & 0.768 \\
SN Ia   & 627 & 0.624 & 0.800 & 0.878 & 0.924 \\
SN II   & 131 & 0.347 & 0.513 & 0.659 & 0.669 \\
SN Ib/c & 66  & 0.058 & 0.061 & 0.061 & 0.070 \\
KN      & 0   & \nodata & \nodata & \nodata & \nodata \\
TDE     & 8   & 0.010 & 0.010 & 0.064 & 0.064 \\
\hline
Transient vs.\ non-transient & 832 & 0.738 & 0.843 & 0.896 & 0.924 \\
\enddata
\end{deluxetable}

\startlongtable
\begin{deluxetable}{lccccc}
\tablecaption{Transformer precision at fixed recall on the validation set. \label{tab:transformer_precision_at_recall}}
\tablehead{
\colhead{Class} & \colhead{$N$} & \colhead{$R \geq 0.95$} & \colhead{$R \geq 0.90$} & \colhead{$R \geq 0.85$} & \colhead{$R \geq 0.80$}
}
\startdata
GALAXY  & 478 & 0.527 & 0.626 & 0.675 & 0.752 \\
QSO     & 200 & 0.306 & 0.741 & 0.850 & 0.920 \\
STAR    & 53  & 0.224 & 0.696 & 0.719 & 0.796 \\
SN Ia   & 627 & 0.858 & 0.891 & 0.927 & 0.938 \\
SN II   & 131 & 0.383 & 0.663 & 0.757 & 0.761 \\
SN Ib/c & 66  & 0.045 & 0.046 & 0.045 & 0.046 \\
KN      & 0   & \nodata & \nodata & \nodata & \nodata \\
TDE     & 8   & 0.163 & 0.163 & 0.389 & 0.389 \\
\hline
Transient vs.\ non-transient & 832 & 0.843 & 0.893 & 0.925 & 0.942 \\
\enddata
\end{deluxetable}

\endgroup

\end{document}